\pdfoutput=1
\documentclass[conference]{IEEEtran}

\usepackage{cite}
\usepackage{amsmath,amssymb,amsfonts}
\usepackage{graphicx}
\usepackage{booktabs}
\usepackage{multirow}
\usepackage{array}
\usepackage{xcolor}
\usepackage{listings}
\usepackage{microtype}
\usepackage{url}
\usepackage{tikz}
\usetikzlibrary{arrows.meta,positioning,shapes.geometric,fit,backgrounds}
\usepackage[hidelinks]{hyperref}

\newcommand{\dramapp}{\texorpdfstring{{\normalfont\scshape DRAMA++}}{DRAMA++}}
\newcommand{\drama}{\texorpdfstring{{\normalfont\scshape DRAMA}}{DRAMA}}
\newcommand{\F}{\mathrm{GF}(2)}
\newcommand{\PA}{\texorpdfstring{\mathrm{PA}}{PA}}
\newcommand{\DA}{\texorpdfstring{\mathrm{DA}}{DA}}
\newcommand{\CA}{\texorpdfstring{\mathrm{CA}}{CA}}
\newcommand{\cmark}{\textbf{\checkmark}}
\newcommand{\xmark}{---}
\newcommand{\pmark}{$\triangle$}

\begin{document}

\title{\dramapp{}: Reverse-Engineering Asymmetric and Hierarchical DRAM Address Mappings}
\author{
  \IEEEauthorblockN{Heechul Yun}
  \IEEEauthorblockA{
    Department of Electrical Engineering and Computer Science\\
    University of Kansas, Lawrence, KS, USA\\
    Email: heechul.yun@ku.edu
  }
}

\maketitle

\begin{abstract}
Accurate DRAM address mappings are essential for microarchitectural security and  performance isolation research. However, classical timing-based reverse-engineering tools such as \drama{} assume clean memory-level parallelism, raw physical-address linearity over GF(2), a single uniform XOR map, and flat bank equivalence---assumptions routinely violated by modern x86-64 (DDR4/DDR5) and ARM64 (LPDDR4/LPDDR5) systems.

This paper presents \dramapp{}~(v2.0), a cross-architecture reverse-engineering framework that systematically eliminates these failure modes via: (1)~L1D cache-set conflict filtering, (2)~automatic PCI/MMIO hole and base-offset normalization ($\PA \to \DA$), (3)~multi-region recovery for asymmetric DIMMs, $N$-way channel interleaving, and non-power-of-two boundaries, and (4)~five-level hierarchy recovery (banks, bank groups, ranks, sub-channels, and memory controllers) using nested GF(2) subspace decomposition. 

Evaluated across nine ARM64 and x86-64 platforms, \dramapp{} achieves exact recovery of up to 512 banks, 3-way modulo channel interleaving, and complete five-level DDR5 and 8-controller LPDDR5 hierarchies---completing end-to-end in 1.4--17.7\,s on 16--256-bank systems (196.9\,s on 512-bank AGX Orin) under zero-flag default settings---outperforming state-of-the-art tools.
\end{abstract}


\section{Introduction}
\label{sec:intro}

Modern multicore processors and embedded Systems-on-Chip (SoCs) rely on increasingly complex DRAM hierarchies---spanning multiple memory controllers, independent DDR5/LPDDR5 sub-channels, ranks, bank groups, and hundreds of internal banks---to sustain high memory bandwidth. Because memory controllers apply undocumented, vendor-specific physical-address hashing functions to distribute accesses across these resources, system software cannot determine which physical addresses contend on the same DRAM bank, bank group, or controller without reverse engineering. Recovering exact address mappings is indispensable for Rowhammer defense and vulnerability analysis~\cite{kim2014rowhammer,pessl2016drama,xiao2016onebit,jattke2024zenhammer}, memory performance isolation~\cite{yun2014palloc,sullivan2026rtas}, 
and memory-subsystem characterization.

Timing-based software reverse engineering, pioneered by \drama{}~\cite{pessl2016drama}, follows a two-stage methodology shared by most subsequent tools. First, a probing stage exploits DRAM row-buffer conflicts: repeatedly accessing and flushing two physical addresses $(f, s)$ takes noticeably longer when they map to different rows of the same bank than when they map to different banks, allowing sampled addresses to be partitioned into same-bank sets. Second, a recovery stage models each bank-index bit as an XOR mask over physical address bits (a linear system over $\mathrm{GF}(2)$~\cite{lidl1997finitefields}). Since two addresses $(a_i, a_j)$ in the same bank yield the same bank index, their XOR difference $a_i \oplus a_j$ must produce $0$ under every true bank mask; collecting these differences lets the solver recover a complete set of independent XOR masks spanning the bank mapping.

\begin{table*}[t]
  \centering
  \caption{Overview of Evaluated Hardware Platforms, Classical Failure Modes, and Recovered DRAM Geometries}
  \label{tab:platforms}
  \scriptsize
  \setlength{\tabcolsep}{3pt}
  \begin{tabular*}{\textwidth}{@{\extracolsep{\fill}}llllr@{}}
    \toprule
    \textbf{Platform (Core)} & \textbf{DRAM Configuration} & \textbf{Classical Failure Mode} & \textbf{Recovered Geometry} & \textbf{Sec.} \\
    \midrule
    Raspberry Pi~5 (A76) & 8\,GiB LPDDR4X ($1{\times}32$b, 2R) & Flat basis misses rank split (\S\ref{sec:hier}) & 16\,bk $\to$ 2\,R (2 tiers) & \S\ref{sec:case_pi5} \\
    Jetson TX2 (A57) & 8\,GiB LPDDR4 ($4{\times}32$b, 2R) & Same-L1D-set serialization (\S\ref{sec:l1d}) & 64\,bk $\to$ 8\,R $\to$ 4\,Ch (3 tiers) & \S\ref{sec:case_tx2} \\
    Orin Nano (A78AE) & 8\,GiB LPDDR5 (4\,MCs, $8{\times}16$b) & Flat basis hides 4-tier hierarchy (\S\ref{sec:hier}) & 128\,bk $\to$ 32\,BG $\to$ 8\,SC $\to$ 4\,MC (4 tiers) & \S\ref{sec:case_orin_nano} \\
    AGX Orin (A78AE) & 64\,GiB LPDDR5 (8\,MCs, 16\,SCs, 2R) & Offset rank split; 4-tier hierarchy (\S\ref{sec:asym}, \S\ref{sec:hier}) & 2 reg.: $2{\times}256$\,bk (4 tiers each) & \S\ref{sec:case_agx} \\
    \midrule
    Ryzen~9 9900X (Zen~5) & 64\,GiB DDR5 ($2{\times}32$G 2R, 4\,SCs) & 2\,GiB PCI hole borrow; 5 tiers (\S\ref{sec:holes}, \S\ref{sec:hier}) & 256\,bk $\to$ 64\,BG $\to$ 8\,R $\to$ 4\,SC $\to$ 2\,Ch & \S\ref{sec:case_ryzen} \\
    Ryzen~5 5500 (Zen~3) & 16\,GiB DDR4 (8G 2R + 8G 1R) & Non-$2^k$ 48\,bk; 1\,GiB PCI hole (\S\ref{sec:holes}, \S\ref{sec:asym}) & 2 reg.: 32\,bk (2R, \texttt{hole}) + 16\,bk (1R) & \S\ref{sec:case_ryzen5} \\
    Core~i5-6500 (Skylake) & 48\,GiB DDR4 Flex ($3{\times}16$G 2R) & 6-bit XOR ch; 32\,GiB Flex split (\S\ref{sec:asym}) & 3 Flex reg.\ (\texttt{alias}), 96\,bk (Bk $\subset$ BG $\subset$ R) & \S\ref{sec:case_skylake} \\
    Core~i7-11700KF (RKL) & 64\,GiB DDR4 ($2{\times}16$G 1R + $2{\times}16$G 2R) & Non-$2^k$ 96\,bk; XOR DIMM sel.\ (\S\ref{sec:asym}) & 2 reg.: 64\,bk (4 tiers) + 32\,bk (3 tiers) & \S\ref{sec:case_rkl} \\
    Core~i7-5930K (HSW-E) & 12\,GiB DDR4 ($3{\times}4$G 1R, 3\,ch) & 3-way mod ch; 1\,GiB PCI hole (\S\ref{sec:holes}, \S\ref{sec:asym}) & 1 reg.\ (\texttt{raw\_ch}): 48\,bk $\to$ 12\,BG $\to$ 3\,Ch & \S\ref{sec:case_x99} \\
    \bottomrule
  \end{tabular*}
\end{table*}

In our prior work~\cite{sullivan2026rtas}, we introduced the initial version of \dramapp{}, which extends the classic \drama{}~\cite{pessl2016drama} by adding ARM64 support and replacing \drama{}'s exponential-time GF(2) solver with a polynomial-time GF(2) nullspace solver to accelerate bank discovery. However, like \drama{}, our initial version still implicitly relied on four classical assumptions:
\begin{enumerate}
  \item \emph{Clean CPU front-end timing}, where alternating uncached loads to distinct cache lines always overlap  unless serialized by a DRAM conflict;
  \item \emph{Raw physical-address linearity over GF(2)}, assuming physical addresses feed XOR bank hashes directly;
  \item \emph{A single global uniform XOR mapping across all of DRAM}, implying a power-of-two bank count and symmetric channels; and
  \item \emph{Flat bank equivalence}, where recovering any arbitrary basis of bank mapping space suffices without considering complex multi-level memory hierarchy.
\end{enumerate}

On contemporary hardware, every one of these assumptions can break in ways that cause silent misrecovery or total solver failure. First, on low-associativity cores such as ARM Cortex-A57 (2-way L1D), same-L1D-set miss and flush interlocks serialize accesses longer than a DRAM row conflict, corrupting unfiltered bank discovery. Second, on x86 systems such as AMD Ryzen~9 9900X, a 2\,GiB PCI/MMIO hole below 4\,GiB shifts high DRAM upward; subtracting this offset inside the memory controller breaks linearity, causing GF(2) solving to fail. Third, asymmetric topologies---such as Flex Memory, mixed 1R/2R DIMMs, $N$-way modulo channel interleaving, and non-power-of-two boundaries---cannot be captured by a single global XOR map. Fourth, modern DDR5 and LPDDR4/5 systems pack hundreds of banks into five nested tiers ($\text{Bank} \subset \text{Bank Group} \subset \text{Rank} \subset \text{Sub-channel} \subset \text{Channel/MC}$). Row-buffer conflict timing alone cannot uncover these hierarchies.

This paper presents \dramapp{}~(v2.0)\footnote{\url{https://github.com/CSL-KU/drama-pp}, release v2.0}, extending the initial version described in our prior RTAS '26 work~\cite{sullivan2026rtas} into a unified DRAM reverse-engineering framework that systematically overcomes all four limitations across x86-64 and ARM64 platforms. Organized in pipeline order, our contributions are:
\begin{enumerate}
  \item \emph{L1D cache-set conflict mitigation (Section~\ref{sec:l1d}):} We analyze same-L1D-set miss/flush serialization and eliminate it via automatic sysfs-derived L1D-set filtering across all pairwise probing stages.
  \item \emph{PCI/MMIO hole and base-offset normalization (Section~\ref{sec:holes}):} We formalize the $\PA \to \DA$ normalization pipeline, introduce \texttt{hole} and \texttt{offset} map directives, and automate physical-gap and base-offset discovery with zero manual configuration.
  \item \emph{Asymmetric and non-power-of-two recovery (Section~\ref{sec:asym}):} We generalize flat maps to an algebraic multi-region model supporting $N$-way modulo channel interleaving, multi-bit nullspace XOR selectors, and non-power-of-two range cuts via bounded backtracking, deterministic RANSAC, and cross-region GF(2) basis alignment.
  \item \emph{Full multi-level DRAM hierarchy recovery (Section~\ref{sec:hier}):} We formulate hierarchy discovery as recovering a five-level chain of nested GF(2) subspaces ($V_{\mathrm{ch}} \subseteq V_{\mathrm{subch}} \subseteq V_{\mathrm{rank}} \subseteq V_{\mathrm{BG}} \subseteq V_{\mathrm{bank}}$) using baseline-normalized pairwise probing, dual-rank affine-coset detection, and multi-cluster serialized latency probing.
  \item \emph{Empirical case studies and tool comparison (Sections~\ref{sec:cases}--\ref{sec:comp}):} We present exact recovered maps, end-to-end runtime breakdowns, and validation across nine diverse platforms (Table~\ref{tab:platforms}), and compare \dramapp{} against state-of-the-art reverse-engineering tools.
\end{enumerate}

\section{Background}
\label{sec:bg}

In this section, we review the hardware organization of modern DRAM subsystems and the timing-based GF(2) reverse-engineering methodology that underpins \dramapp{}.

\subsection{Modern DRAM Hierarchy and Channel Organization}\label{sec:bg_memory}
A modern DRAM subsystem is organized hierarchically from coarse to fine parallelism: independent \emph{memory controllers/channels}, \emph{sub-channels}, \emph{ranks}, \emph{bank groups}, and \emph{banks}, each containing a 2D array of rows and columns plus a row buffer. Two recent JEDEC architectural shifts directly affect reverse engineering.

First, under DDR5~\cite{jedec2020ddr5}, unlike DDR4's single 64-bit channel per DIMM, every DDR5 DIMM splits into two independent 32-bit sub-channels (Channel~A and Channel~B) with separate command/address buses and 32 banks per rank (8\,BGs $\times$ 4\,banks), doubling independent bank counts (e.g., two dual-rank DDR5 DIMMs yield $2 \times 2 \times 2 \times 32 = 256$ banks).

Second, LPDDR5 vs.\ LPDDR4~\cite{jedec2014lpddr4,jedec2020lpddr5} changes burst-length pairing. LPDDR4/4X typically operates in BL16 mode (32\,B per 16-bit sub-channel), forcing controllers to pair two 16-bit sub-channels in lockstep to serve 64\,B cache lines. From a software perspective, a single 64\,B cache-line access therefore always touches two physical banks simultaneously, effectively halving the observable logical bank count. By contrast, LPDDR5 makes BL32 ($16\,\text{bits} \times 32 = 64\,\text{B}$) a primary operating mode, allowing each 16-bit sub-channel to operate independently with 16 banks (4\,BGs $\times$ 4\,banks) and exposing all physical banks to reverse-engineering software.

\subsection{Timing Side-Channel Probing and GF(2) Solving}\label{sec:bg_reverse}
To discover which physical addresses share a DRAM bank, \drama{}~\cite{pessl2016drama}---and most DRAM reverse-engineering tools---measure the pairwise access latency $T(f, s)$ of an alternating load-and-flush loop (simplified pseudocode; implementations use \texttt{volatile} accesses and memory/compiler barriers to prevent reordering):
\begin{lstlisting}[language=C++]
for (size_t j = 0; j < inner; ++j) {
    sink += *f;
    sink += *s;
    clflush(f);  clflush(s);  // DC CIVAC on ARM64
}
\end{lstlisting}
When $f$ and $s$ map to different banks, a processor with non-blocking caches can overlap both cache misses ($\mathrm{MLP} \approx 2$), allowing them to be serviced quickly via bank-level parallelism in memory. When they map to different rows of the same bank, however, the memory controller serializes them with a precharge and activate ($t_{\mathrm{RP}} + t_{\mathrm{RCD}}$), producing a measurable upper cluster in the timing histogram. This latency gap is what reverse-engineering software exploits to identify sets of addresses that belong to each bank in the system, known as same-bank address sets.

When a memory controller maps a physical address $a$ to an $m$-bit bank index using XOR-based hashing, each bit of the bank index is computed by XORing a specific subset of address bits---represented as a bitmask. If two addresses $a_i$ and $a_j$ land in the same bank, they produce the same bank index. Equivalently, their bitwise difference ($a_i \oplus a_j$) must yield zero parity under every bank bitmask (since matching bits cancel out under XOR). By collecting these XOR differences across all discovered same-bank address sets, we form a system of linear equations over GF(2) where the bank bitmasks are the unknowns. Solving this system recovers a complete set of $m$ independent XOR masks spanning the bank-mapping space.

\section{\dramapp{} System Overview}
\label{sec:overview}
Before detailing our new solutions in Sections~\ref{sec:l1d}--\ref{sec:hier}, we briefly trace the evolution from the original \drama{} tool to the initial version of \dramapp{}, highlight the limitations that still remain on modern hardware, and introduce the end-to-end \dramapp{} (v2.0) pipeline.

\subsection{From \drama{} to Initial \dramapp{}}
The original \drama{} framework~\cite{pessl2016drama} established the standard timing-based methodology for DRAM reverse engineering: probing address pairs to form same-bank sets, then searching for XOR masks that map those sets to unique bank indices, as summarized in Section~\ref{sec:bg_reverse}. However, as a research prototype built for older x86 systems, \drama{} suffered from three practical limitations: (1)~it relied exclusively on x86-specific instructions (\texttt{rdtsc} and \texttt{clflush}), leaving ARM64 platforms unsupported; (2)~it used a bounded-weight brute-force search over candidate XOR masks that scales poorly as bank counts and address widths grow; and (3)~it relied on a timing probe susceptible to measurement jitter, degrading discovery robustness.

The initial version of \dramapp{}~\cite{sullivan2026rtas} (henceforth called v1.0) addressed these bottlenecks while preserving \drama{}'s core foundation.
First, it added native ARM64 support using \texttt{cntvct\_el0} (for timing measurements) and \texttt{DC CIVAC} (for cache flushing).
Second, it redesigned the timing measurement loops for improved robustness and portability.
Third, it fixed several logical bugs---including one that excluded upper physical address bits from recovery---significantly improving recovery coverage and correctness.
Fourth, it replaced \drama{}'s exponential-time brute-force search with a polynomial-time GF(2) solver: using incremental 64-bit Gaussian elimination over the $w$ active address bits, the solver computes the exact nullspace across $N$ collected address-difference samples in $O(N \cdot w)$ time, followed by minimum-weight basis compaction and strict verification against all sampled addresses.

\subsection{Remaining Limitations on Modern Systems}
While \dramapp{} v1.0 made uniform bank discovery fast, robust, and portable, it still inherited the four classical assumptions outlined in Section~\ref{sec:intro}, each of which can break on modern hardware: (1)~low-associativity cores can serialize same-L1D-set misses into false latency spikes exceeding true DRAM row conflicts (Section~\ref{sec:l1d}); (2)~firmware PCI/MMIO holes and controller base offsets inject binary borrows that break raw-$\PA$ GF(2) linearity (Section~\ref{sec:holes}); (3)~asymmetric DIMM capacities, mixed 1R/2R populations, and $N$-way modulo channel interleaving defy any single uniform XOR map (Section~\ref{sec:asym}); and (4)~an arbitrary flat basis of the bank-mapping space obscures nested bank groups, ranks, sub-channels, and memory controllers (Section~\ref{sec:hier}).

\subsection{End-to-End \dramapp{} v2.0 Pipeline}

\begin{figure*}[t]
\centering
\begin{tikzpicture}[
  font=\scriptsize,
  node distance=3.5mm and 5.5mm,
  box/.style={rectangle, rounded corners=2pt, draw=black!75, fill=blue!6, text width=3.45cm, align=center, minimum height=1.28cm, inner sep=3.5pt},
  sbox/.style={rectangle, rounded corners=2pt, draw=black!75, fill=teal!8, text width=4.55cm, align=center, minimum height=1.28cm, inner sep=3.5pt},
  hbox/.style={rectangle, rounded corners=2pt, draw=black!75, fill=orange!10, text width=4.15cm, align=center, minimum height=1.28cm, inner sep=3.5pt},
  outlbl/.style={rectangle, rounded corners=2pt, draw=black!50, dashed, fill=black!3, text width=2.35cm, align=center, minimum height=1.10cm, inner sep=3pt},
  arr/.style={-{Stealth[length=2mm]}, semithick, draw=black!80}
]
  \node[box] (p0) {\textbf{1. Measurement (\S\ref{sec:l1d})}\\[1pt]
    Auto bank-count pilot;\\
    sysfs L1D-set filtering;\\
    row-conflict bank clustering};
  \node[sbox, right=of p0] (p1) {\textbf{2. Normalization \& Solving (\S\ref{sec:holes}--\ref{sec:asym})}\\[1pt]
    Auto PCI \texttt{hole}/\texttt{offset} ($\PA\to\DA$);\\
    GF(2)+RANSAC; $N$-way \texttt{interleave};\\
    XOR/range splitting, alignment \& \texttt{alias}};
  \node[hbox, right=of p1] (p2) {\textbf{3. Hierarchy Decomposition (\S\ref{sec:hier})}\\[1pt]
    Two-stage pairwise BG;\\
    Dual-rank affine coset ($t_{\mathrm{RTRS}}$);\\
    Multi-cluster $L_\infty$ MC + SC; 5-tier basis};
  \node[outlbl, right=of p2] (out) {\textbf{Verified \texttt{map.txt}}\\[1pt]
    Region- \& tier-aware\\
    address lookup\\
    (Bk/BG/Rk/SC/MC)};

  \draw[arr] (p0) -- (p1);
  \draw[arr] (p1) -- (p2);
  \draw[arr] (p2) -- (out);

  \node[below=3.5mm of p2, font=\scriptsize\itshape, text=black!75] (fast) {Fast hierarchy-only path: bin live addresses via existing \texttt{map.txt} $\to$ Phase 3 directly (0.2--7.5\,s)};
  \draw[arr, dashed, draw=black!55] (fast.north) -- (p2.south);
\end{tikzpicture}
\caption{End-to-end \dramapp{} (v2.0) three-phase pipeline integrating L1D-set filtering, automatic PCI/MMIO hole normalization, multi-region asymmetric solving, and five-level DRAM hierarchy recovery.}
\label{fig:pipeline}
\end{figure*}
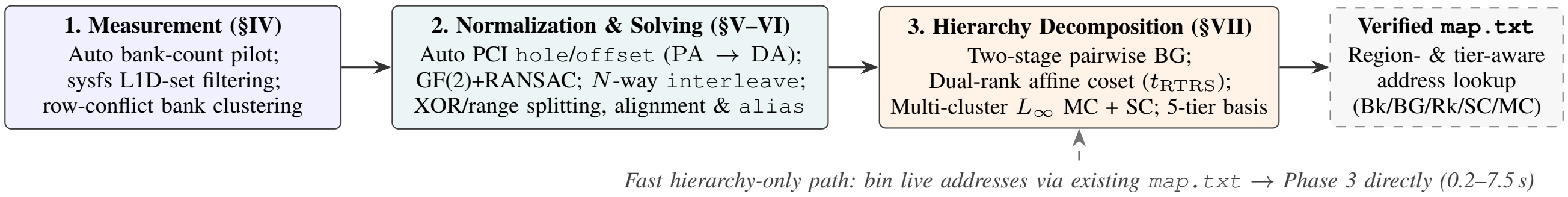

\dramapp{} v2.0 eliminates all four limitations in a unified three-phase pipeline (Figure~\ref{fig:pipeline}).

In \emph{Phase~1 (Measurement, Section~\ref{sec:l1d})}, \dramapp{} sizes the sampling pool, detects the expected bank count, and clusters verified same-bank address sets using timer-scaled loop amplification, minimum/median noise filtering, and histogram-valley thresholding while automatically filtering out same-L1D-set pairs.

In \emph{Phase~2 (Normalization and Region Solving, Sections~\ref{sec:holes}--\ref{sec:asym})}, the solver fits exact GF(2) models (with a RANSAC~\cite{fischler1981ransac} fallback), automatically discovers PCI/MMIO holes and base offsets ($\PA \to \DA$), handles $N$-way channel de-interleaving, and recursively partitions asymmetric RAM into aligned, alias-unified regions.

In \emph{Phase~3 (Hierarchy Decomposition, Section~\ref{sec:hier})}, \dramapp{} applies inter-bank pairwise and multi-cluster serialized latency probing within each region to decompose banks into nested bank-group, rank, sub-channel, and controller subspaces, emitting a verified hierarchical \texttt{map.txt} that resolves any physical address across all five tiers.

\dramapp{} runs entirely in user space on stock Linux kernels across x86-64 and ARM64 with zero out-of-tree kernel modules (preserving Secure Boot), using unprivileged \texttt{cntvct\_el0} (ARM64) or \texttt{rdtsc} (x86-64) and standard root privileges (\texttt{CAP\_SYS\_ADMIN}) solely for \texttt{/proc/self/pagemap} physical-address lookup.
Under zero-flag defaults, it auto-sizes the sampling pool to cover $>50\%$ of installed RAM (spanning PCI holes, rank splits, and Flex boundaries) and detects the expected bank count via SMBIOS/SPD/EDAC metadata when present. When such metadata is unavailable (as on ARM64 SoCs), a \emph{PA-stratified timing pilot} probes base addresses drawn across physical-address quantiles against L1D-disjoint candidates and estimates bank count $\hat{B}$ from observed conflict frequencies (handling both uniform and asymmetric bank densities before rounding to the nearest valid hardware bank count).

\section{Eliminating L1D Cache-Set Conflict Serialization}
\label{sec:l1d}

This section analyzes how L1 data-cache set conflicts serialize uncached timing probes on low-associativity cores and describes \dramapp{}'s automatic filtering mechanism. We first explain the underlying microarchitectural interlocks and the failure modes they induce, then present our mitigation.

\subsection{Microarchitectural Mechanism}
The alternating load-and-flush timing probe assumes the CPU cache hierarchy itself does not serialize misses to distinct cache lines $f$ and $s$. On processors with non-blocking caches~\cite{kroft1981lockup}, Miss Status Handling Registers (MSHRs) allow multiple outstanding misses to overlap in flight (achieving $\mathrm{MLP} \approx 2$ for the two-line probe) and coalesce secondary misses targeting the \emph{same} cache line into a single fill~\cite{farkas1994nonblocking}.

However, on certain cores, accessing and flushing two \emph{distinct} cache lines that map to the \emph{same L1D cache set} destroys this overlap and serializes the accesses inside the core due to two microarchitectural interlocks. First, a \emph{same-set MSHR/linefill interlock} checks for pending-miss hazards using only the \emph{L1D cache-set index bits} rather than the full cache-line tag. Doing so avoids the complexity of managing concurrent fills, victim selection, and duplicate-line hazards within a single set---especially in low-associativity caches such as Cortex-A57's 2-way 32\,KiB L1D~\cite{arm_cortex_a57_trm}, where two concurrent fills span the entire set. Consequently, a second miss to a different line in the same set is falsely treated as a conflict and stalled until the first fill retires. Second, a \emph{cache-maintenance vs.\ linefill hazard} forces explicit invalidations (\texttt{DC CIVAC}/\texttt{clflush}) to synchronize with active Line Fill Buffers (LFBs) before broadcasting to the Point of Coherency; when the load/store unit tracks in-flight fills by set index, this stalls both the flush and subsequent loads.

Crucially, this produces a four-class latency hierarchy with two pathological properties (quantified on Jetson TX2 in Section~\ref{sec:case_tx2}): \emph{signal inversion}, where the same-L1D-set serialization penalty exceeds a true DRAM row-buffer conflict, and \emph{linear additivity}, where pairs sharing both an L1D set and a DRAM bank (different rows) stack both penalties.
Because the L1D interlock holds the second load inside the core until the first fill retires, the two stalls occur sequentially rather than in parallel: the second access only encounters the DRAM row conflict \emph{after} the serialization stall completes, spawning a third spurious latency plateau above both individual signals.

\subsection{Failure Modes}
Without targeted mitigation, same-L1D-set pairs can contaminate timing measurements by appearing as false latency spikes \emph{above} the true DRAM row-conflict latency. As a result, different-bank addresses that share the base address's L1D set can be misclassified as same-bank pairs---a fatal error for exact GF(2) solving, which (in its initial zero-outlier formulation) cannot tolerate any false positives in the sampled bank sets. Even when the clustering threshold instead shifts upward toward the L1D-conflict gap, valid same-bank members are discarded and discovery stalls prematurely, while the same spurious spikes also corrupt duplicate-base checks and obscure smaller inter-bank hierarchy deltas.

\subsection{Mitigation: L1D Set-Conflict Filtering}
To eliminate these false latency spikes, \dramapp{} applies same-L1D-set filtering during timing measurements: whenever it selects a candidate address to pair with a base address, it skips any candidate that maps to the same L1D cache set. To determine the cache geometry at runtime, \dramapp{} pins execution to the target core and reads the level-1 Data  cache's line size ($L$) and the number of sets ($S$) from the Linux kernel's sysfs interface. When both $L$ and $S$ are powers of two, the contiguous L1D set-index bitmask is
\begin{equation}
  M_{\mathrm{set}} = (S - 1) \cdot L,
\end{equation}
so two physical addresses $a$ and $b$ map to the same L1D set if and only if $((a \oplus b) \mathbin{\&} M_{\mathrm{set}}) = 0$.
For example, this yields $M_{\mathrm{set}} = \texttt{0x3fc0}$ (bits \texttt{[13:6]}) on Cortex-A57 ($L=64, S=256$).
Filtering is enabled by default (with an optional override for diagnostics) and falls back to a conservative default if sysfs metadata is unavailable.

This L1D-set check is enforced across all three pairwise probing stages: during \emph{same-bank pool scans}, candidates sharing the base address's L1D set are skipped but retained in the address pool so they are still discovered by bases in other L1D sets; during \emph{duplicate-base verification}, candidate members colliding in L1D are skipped; and during \emph{inter-bank hierarchy probing}, representative bank-pair addresses are filtered to be L1D-disjoint prior to timing.
\section{PCI/MMIO Hole and Base-Offset Normalization}
\label{sec:holes}

Firmware PCI/MMIO holes and memory-controller base offsets introduce non-linear address shifts that break raw-$\PA$ GF(2) solving. Below, we explain how offset subtraction injects cascading binary borrows and present \dramapp{}'s unified normalization model and automatic gap/offset discovery.

\subsection{Binary-Borrow Non-Linearity Over GF(2)}
On x86-64 (and many ARM64) systems, firmware carves out a contiguous \emph{PCI/MMIO hole} $[H_{\mathrm{start}}, H_{\mathrm{end}}]$ below 4\,GiB (typically $T = H_{\mathrm{end}} + 1 = \texttt{0x100000000}$) for PCIe configuration space, GPU BARs, and platform MMIO, remapping displaced DRAM above 4\,GiB. Inside the memory controller (e.g., AMD Data Fabric/UMC or Intel IMC/TAD), the hole is subtracted first to form a contiguous \emph{normalized DRAM address} ($\DA$):
\begin{equation}
  \DA(\PA) =
  \begin{cases}
    \PA, & \text{if } \PA < H_{\mathrm{start}}, \\
    \PA - H_{\mathrm{size}}, & \text{if } \PA \ge T,
  \end{cases}
  \label{eq:pa_to_da}
\end{equation}
where $H_{\mathrm{size}} = T - H_{\mathrm{start}}$, and addresses in $[H_{\mathrm{start}}, H_{\mathrm{end}}]$ represent non-DRAM MMIO.

Because XOR bank hashes operate on $\DA$ rather than raw $\PA$, subtracting $H_{\mathrm{size}}$ breaks GF(2) linearity whenever bank hashes fold in address bits above the hole's alignment and lower bits trigger borrows across them. For a 2\,GiB hole ($H_{\mathrm{size}} = 2^{31}$), subtracting $2^{31}$ from $\PA \ge 4\,\text{GiB}$ flips bit~31 with \emph{no borrow} when $\PA[31] = 1$, but \emph{borrows from bit~32}---cascading into bits 33, 34, 35, $\ldots$ across runs of zeros---whenever $\PA[31] = 0$. Since modern DDR5 controllers fold upper row bits (30--35) into bank hashes, raw-$\PA$ GF(2) recovery exhibits a deceptive failure mode: sampling within a single aligned 1\,GiB hugepage holds bits 30--35 constant, turning the borrow into a constant parity offset that raw-$\PA$ solving silently absorbs while emitting \emph{truncated} masks missing bits 30--35. Conversely, multi-GiB sampling exposes all upper bits, causing raw-$\PA$ GF(2) solving to fail.

\subsection{Physical-to-DRAM Normalization and Automatic Recovery}
\begin{figure}[t]
\centering
\resizebox{\columnwidth}{!}{%
\begin{tikzpicture}[
  font=\scriptsize,
  mem/.style={rectangle, draw=black!75, minimum width=1.95cm, align=center, inner sep=2pt},
  arr/.style={-{Stealth[length=1.7mm]}, semithick, draw=black!80}
]
  \node[font=\scriptsize\bfseries] (lhd) at (0, 2.35) {System PA};
  \node[mem, fill=blue!12, minimum height=0.68cm] (pa_low) at (0, 1.72) {Low DRAM\\(2\,GiB)};
  \node[mem, fill=red!14, minimum height=0.64cm, below=0pt of pa_low] (pa_hole) {PCI/MMIO Hole\\(2\,GiB, invalid)};
  \node[mem, fill=teal!14, minimum height=1.0cm, below=0pt of pa_hole] (pa_hi) {High DRAM\\(62\,GiB remapped)};

  \node[left=1.5pt of pa_low.north west, anchor=north east, font=\tiny\ttfamily] {0x000000000};
  \node[left=1.5pt of pa_hole.north west, anchor=north east, font=\tiny\ttfamily] {0x080000000};
  \node[left=1.5pt of pa_hi.north west, anchor=north east, font=\tiny\ttfamily] {0x100000000};
  \node[left=1.5pt of pa_hi.south west, anchor=south east, font=\tiny\ttfamily] {0x107fffffff};

  \node[font=\scriptsize\bfseries] (rhd) at (4.15, 2.35) {Normalized DA};
  \node[mem, fill=blue!12, minimum height=0.68cm] (da_low) at (4.15, 1.72) {Low DRAM\\(2\,GiB)};
  \node[mem, fill=teal!14, minimum height=1.16cm, below=0pt of da_low] (da_hi) {High DRAM\\(62\,GiB contig.)};
  \node[rectangle, rounded corners=2pt, draw=black!75, fill=orange!12, minimum width=1.95cm, minimum height=0.5cm, align=center, below=2.8mm of da_hi] (xor) {Eval XOR on $\DA$\\$\to \text{bank ID}\in[0,255]$};

  \node[right=1.5pt of da_low.north east, anchor=north west, font=\tiny\ttfamily] {0x000000000};
  \node[right=1.5pt of da_hi.north east, anchor=north west, font=\tiny\ttfamily] {0x080000000};
  \node[right=1.5pt of da_hi.south east, anchor=south west, font=\tiny\ttfamily] {0x0fffffffff};

  \draw[arr] (pa_low.east) -- node[above, font=\tiny] {$\DA = \PA$} (da_low.west);
  \draw[arr, draw=teal!70!black] (pa_hi.east) -- node[above, sloped, font=\tiny] {$\PA - \texttt{0x80000000}$} (da_hi.west);
  \draw[arr] (da_hi.south) -- (xor.north);
\end{tikzpicture}%
}
\caption{Physical-to-DRAM address normalization ($\PA\to\DA$) on AMD Ryzen~9 9900X across the 2\,GiB PCI/MMIO hole (\texttt{0x80000000}--\texttt{0xffffffff}).}
\label{fig:pci_hole}
\end{figure}
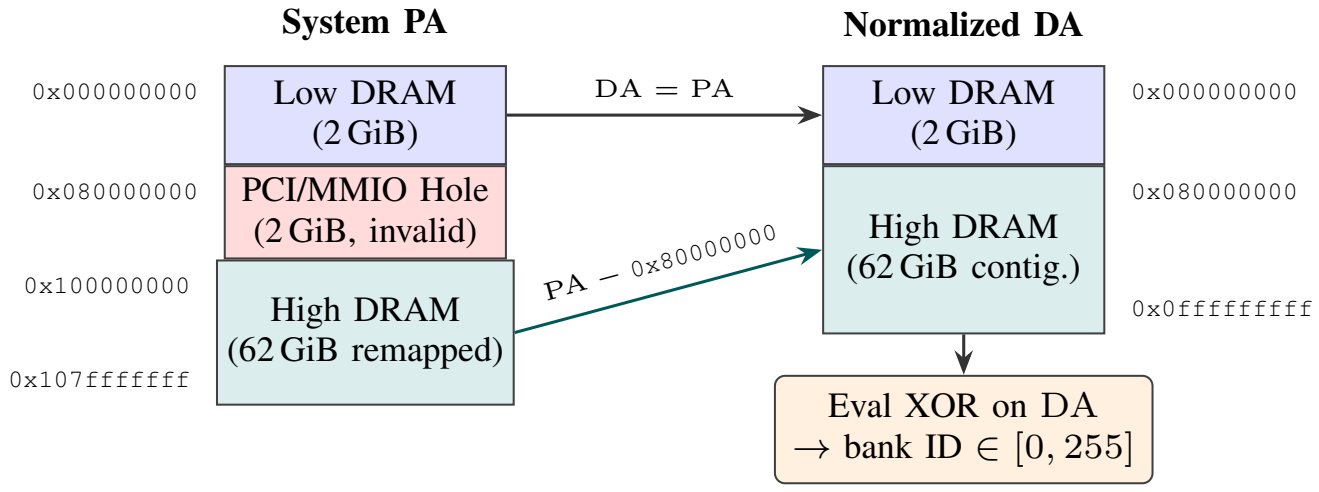

Whenever raw-$\PA$ GF(2) fitting fails, \dramapp{} automatically searches for PCI/MMIO holes and base offsets with zero user configuration (incurring zero overhead when raw $\PA$ is already linear). First, the solver scans the sorted observed physical addresses for large empty gaps, prioritizing gaps near the 4\,GiB boundary and the widest unpopulated spans. For each gap, it tests aligned candidate upper boundaries $T$ (including 4\,GiB and the coarsest power-of-two boundary separating the two sides of the gap) along with aligned hole sizes $H_{\mathrm{size}}$ ordered from coarsest to finest alignment, handling both power-of-two (e.g., 2\,GiB) and non-power-of-two (e.g., 1.5\,GiB) holes. When all sampled addresses lie above a nonzero base, the solver similarly tests unconditional Target Address Decoder (TAD) base offsets below $\min(\PA)$. Each candidate normalization is checked first with a strict zero-outlier GF(2) pass, falling back to deterministic RANSAC refitting only if strict recovery fails.

\dramapp{} records the recovered normalization in the map file before XOR evaluation using either \texttt{hole} (when samples straddle an unpopulated gap, unifying low and high RAM as in Figure~\ref{fig:pci_hole} while rejecting in-hole MMIO addresses) or \texttt{offset} (when all sampled addresses lie above a hole or nonzero controller base, unconditionally computing $\DA = \PA - \text{offset}$).

\section{Asymmetric and Non-Power-of-Two Memory Configuration Support}
\label{sec:asym}

To handle real-world asymmetric DIMM populations, non-power-of-two interleaving, and offset rank boundaries, this section generalizes DRAM address-map recovery beyond single uniform XOR maps. We first summarize how these topologies break global GF(2) assumptions, then detail our multi-region model and recursive region-discovery solver.

\subsection{Why Asymmetric Topologies Break Global GF(2) Maps}

Real workstations, servers, and embedded SoCs routinely deviate from symmetric $2^k$-bank layouts in four ways.  

First, \emph{non-power-of-two $N$-way channel interleaving} occurs when a system populates, for example, three channels on a quad-channel board or six channels on a server, activating modulo interleaving ($\mathrm{ch} = (\DA \gg s) \bmod W$ with $W \in \{3, 5, 6, 7, 12\}$), where $s$ is the bit-shift specifying the $2^s$-byte interleave granularity (e.g., $s=6$ for 64\,B cache lines or $s=12$ for 4\,KiB pages); because integer division by $W$ propagates carries across bits, it breaks the raw-$\PA$ GF(2) nullspace.

Second, \emph{unequal channel capacities} (such as Intel Flex Memory~\cite{intel_flex_memory}) interleave only the overlapping portion of memory across channels---for instance, pairing 32\,GiB on Channel~A with 16\,GiB on Channel~B interleaves the lower 32\,GiB across both channels and falls back to single-channel addressing above the Flex boundary, producing different mapping functions in each zone. 

Third, \emph{mixed single-rank and dual-rank DIMMs} create non-power-of-two bank counts across channels (e.g., $32 + 16 = 48$ banks on a dual-channel system) selected by single-bit or multi-bit XOR channel hashes.

Finally, \emph{non-power-of-two offset rank splits} arise on SoCs whose DRAM starts at a nonzero base address---such as \texttt{0x80000000} on Jetson AGX Orin---shifting a 32\,GiB rank split to \texttt{0x880000000} (34\,GiB), a boundary that is non-linear in raw $\PA$.

\subsection{Multi-Region Address Model}

To reduce all four asymmetric topologies above to standard GF(2) linear recovery, \dramapp{} models a platform's memory map as an ordered set of disjoint \emph{regions}---each representing a slice of RAM governed by a single uniform XOR bank map. Evaluating a physical address $\PA$ proceeds in three conceptual steps:

\emph{1) Region selection via physical bounds and XOR selectors.}
Every valid DRAM address matches \emph{exactly one} region. Regions are separated either by contiguous physical address bounds (capturing Flex boundaries and non-power-of-two offset rank splits) or by linear XOR parity predicates over normalized address bits (separating asymmetric channels or DIMM slots that share the same physical address range, such as mixed 1R+2R DIMMs).

\emph{2) Address linearization ($\PA \to \DA \to \CA$).}
Within the matched region, \dramapp{} removes non-linear arithmetic before applying XOR masks. First, it applies any PCI/MMIO hole or base-offset normalization ($\PA \to \DA$, Section~\ref{sec:holes}). For non-interleaved regions, the linearized channel address is simply $\CA = \DA$. For $W$-way modulo-interleaved regions with $2^s$-byte chunks, writing the chunk index as $q = \lfloor \DA / 2^s \rfloor$ and intra-chunk offset as $r = \DA \bmod 2^s$, de-interleaving recovers the owning channel $\mathrm{ch}$ and contiguous per-channel address $\CA$:
\begin{equation}
  \mathrm{ch} = q \bmod W, \qquad
  \CA = \lfloor q / W \rfloor \cdot 2^s + r.
  \label{eq:interleave}
\end{equation}
Intuitively, $\mathrm{ch}$ identifies which channel owns the chunk, while $\lfloor q / W \rfloor$ strips out the other $W-1$ channels so that multiplying by $2^s$ and restoring $r$ yields a linear per-channel address space where standard XOR masks apply. (On controllers that compute channel modulo before subtracting a PCI hole---such as Haswell-E in Section~\ref{sec:case_x99}---$\mathrm{ch}$ is evaluated on raw $\PA$ while $\CA$ still uses normalized $\DA$; a region may also cover a single channel when channels host unequal DIMM geometries.)

\emph{3) Local XOR mapping and cross-region aliasing.}
Finally, the region evaluates its local GF(2) XOR bank (and hierarchy) masks over $\CA$. By default, each region's local bank IDs are assigned a disjoint block of global IDs. When the same physical banks appear under two addressing regimes---such as Channel~A spanning both dual- and single-channel zones in Intel Flex Memory (Section~\ref{sec:case_skylake})---the second region \emph{aliases} the first region's global ID block rather than allocating new IDs, unifying bank and hierarchy labels across regimes without double-counting physical banks.

\subsection{Automatic Region Discovery}

When a single global GF(2) map fails to fit the observed bank sets, \dramapp{} recursively partitions the physical address space top-down. At each node, it tries three ways to split or de-interleave the region, uses bounded backtracking to prevent artificial bank fragmentation, and finishes with outlier handling and basis alignment.

\emph{Symmetric and asymmetric $N$-way de-interleaving.}
To undo modulo channel interleaving before fitting XOR masks, the solver scans candidate widths $W$, granularity shifts $s$, and hole/TAD offsets for bank sets whose channel residue remains constant within each bank---testing both hole-normalized $\DA$ and raw-$\PA$ channel selection when samples straddle a PCI/MMIO hole so low and high DRAM unify into a single region (Section~\ref{sec:case_x99}). It first attempts a single shared XOR basis across all $W$ channels. If the channels host distinct DIMM geometries, it instead ranks candidate offsets by how many channels fit cleanly, groups bank sets by their dominant channel, specializes each group to that channel, and recurses independently per channel.

\emph{Nullspace multi-bit XOR channel selectors.}
When asymmetric DIMMs are separated by an undocumented XOR hash rather than a single address bit, brute-forcing bit combinations quickly becomes intractable. \dramapp{} exploits a simple invariant: because every bank resides on one channel, the true channel-selector hash must evaluate to a constant bit across all addresses in each bank, meaning it already lies in the parent region's GF(2) same-bank nullspace. The solver records each nullspace vector's binary split across the discovered banks (its \emph{bank-partition signature}), discards constant vectors, reduces each distinct partition to its lowest-weight mask, and tests these multi-bit selectors alongside single-bit selectors.

\emph{Data-driven physical range boundaries.}
To locate non-power-of-two Flex or rank splits without scanning a fixed grid, \dramapp{} derives candidate split boundaries directly from adjacent sorted addresses $(a_{i-1}, a_i)$: for each pair, the highest bit position $b$ where $a_{i-1}$ and $a_i$ differ defines the coarsest $2^b$-aligned address separating them ($\lfloor a_i / 2^b \rfloor \cdot 2^b$). Candidates are tried from coarsest to finest alignment, testing natural hardware boundaries first and refining automatically as sub-regions shrink; power-of-two boundaries reduce directly to single-bit selectors (e.g., \texttt{PA[35]} on Skylake, Section~\ref{sec:case_skylake}), while non-power-of-two boundaries emit explicit physical range bounds (e.g., \texttt{0x880000000} on AGX Orin, Section~\ref{sec:case_agx}).

\emph{Zero-fragmentation bounded backtracking.}
Greedy range splitting can produce clean partitions that nevertheless miscount banks. For example, in a 1R+2R dual-channel system where dual-rank Channel~0 splits at a rank boundary while single-rank Channel~1 spans all of RAM, cutting at the rank boundary cleanly separates both halves yet splits each of Channel~1's 16 banks in two---reporting 64 bank IDs instead of 48. To prevent this, \dramapp{} tracks bank repetition when splitting a parent set $P$ into children $A$ and $B$ via $\mathrm{repeated} = |A| + |B| - |P|$. Whenever the lowest-loss split yields $\mathrm{repeated} > 0$, it runs bounded backtracking over lossless ($\mathrm{repeated} = 0$) alternatives---such as channel selectors---and picks the solution with minimal fragmentation and the fewest regions.

\emph{Outlier tolerance, basis alignment, and alias unification.}
If strict zero-outlier fitting fails, \dramapp{} falls back to deterministic RANSAC refitting, assigning bank sets to intervals by majority side so stray cross-boundary outliers do not corrupt valid splits while genuine spanning banks (e.g., a Flex channel crossing dual- and single-channel zones) are preserved. When adjacent regions share the same underlying GF(2) bank-mapping subspace, it aligns their XOR bases consistently (e.g., AGX Orin Ranks~0 and~1, Section~\ref{sec:case_agx}). Finally, whenever two regions share physical banks across different addressing regimes (such as Intel Flex Memory on Skylake, Section~\ref{sec:case_skylake}), \dramapp{} solves the exact linear mapping between their local bank codes on the shared banks and transforms the second region's basis so both regions alias to identical global bank, BG, and rank IDs.

\section{Full Multi-Level DRAM Hierarchy Recovery}
\label{sec:hier}

In this section, we describe how \dramapp{} decomposes a flat bank-mapping space into its full five-level hardware hierarchy---banks, bank groups, ranks, sub-channels, and memory controllers. We formalize hierarchy discovery as recovering a nested flag of GF(2) subspaces, detail our pairwise and multi-cluster serialized probes, and present the multi-level subspace solver pipeline.

\subsection{Algebraic Model: Flag of Nested GF(2) Subspaces}
Within each linear region recovered in Sections~\ref{sec:holes}--\ref{sec:asym}, same-bank timing identifies an $m$-dimensional vector space $V_{\mathrm{bank}} \subseteq \F^{64}$ (representing $2^m$ banks), which can be written using any set of $m$ linearly independent XOR masks---changing between equivalent bases via an invertible $m \times m$ binary matrix does not alter which addresses share a bank. Crucially, greedy minimum-weight basis compaction over $V_{\mathrm{bank}}$ often selects \emph{mixed} masks rather than pure hardware ones: when bank-within-BG and BG/channel hashes share physical address bits, XORing those masks together cancels out the shared bits and yields shorter masks (Section~\ref{sec:case_orin_nano}).

Because physical containment is strictly hierarchical (same bank $\Rightarrow$ same BG $\Rightarrow$ same rank $\Rightarrow$ same sub-channel $\Rightarrow$ same channel), the corresponding XOR subspaces form a five-level \emph{flag of nested subspaces}:
\begin{equation}
  V_{\mathrm{ch}} \subseteq V_{\mathrm{subch}} \subseteq V_{\mathrm{rank}} \subseteq V_{\mathrm{BG}} \subseteq V_{\mathrm{bank}} \subseteq \F^{64}.
  \label{eq:flag}
\end{equation}
Equivalently, viewing each bank via its $m$-bit local bank code in $\F^m$, two banks with codes $c_a$ and $c_b$ share hierarchy level $\ell$ if and only if every linear mask in $V_\ell$ assigns them the same bit---that is, their XOR difference $d = c_a \oplus c_b$ lies in the kernel subspace $K_\ell \subseteq \F^m$ satisfying $V_\ell = K_\ell^\perp$:
\begin{equation}
  \{0\} \subseteq K_{\mathrm{BG}} \subseteq K_{\mathrm{rank}} \subseteq K_{\mathrm{subch}} \subseteq K_{\mathrm{ch}} \subseteq \F^m.
  \label{eq:dual_flag}
\end{equation}
Working with these $m$-bit XOR differences $d \in K_\ell$ (the dual bank-code space) delivers three decisive advantages:
(1)~it collapses the search space from 64 physical address bits to $m$ local bank bits; (2)~it amplifies the signal-to-noise ratio (SNR) by $\sqrt{N}$, because every non-zero XOR difference $d$ partitions the $2^m$ banks into $N = 2^{m-1}$ disjoint pairs $(c, c \oplus d)$ whose timing measurements can be pooled to average out noise; and (3)~it provides strong algebraic self-verification, since any genuine $k$-way hierarchy grouping ($k = 2^r$, defined by $r$ independent bits) must be closed under XOR (forming a GF(2) subspace where $x, y \in K \Rightarrow x \oplus y \in K$)---a constraint that noisy measurements rarely satisfy by chance.

\subsection{Hardware Probing Methodology}
\dramapp{} executes two primary probes per recovered region, backed by an automatic dual-core bandwidth fallback:

\emph{Two-stage pairwise contention probing.} To measure bank-pair latency $T(a, b)$ while suppressing cache-set conflicts and OS jitter, \dramapp{} runs alternating loads over L1D-disjoint address pairs (Section~\ref{sec:l1d}) and records minimum latency. For regions up to 128 banks, it probes all $\binom{B}{2}$ pairs directly. For larger regions (e.g., 256-bank ranks on AGX Orin), a sparse Stage~A pass probes 32 anchor banks against all $B$ banks to identify bank groups, after which a dense Stage~B pass probes representative pairs across all bank groups---preserving sub-channel SNR while keeping 512-bank hierarchy probing to just a few seconds (Table~\ref{tab:timing}).

\emph{Multi-cluster serialized single-address probing.} 
\dramapp{} issues memory-fenced single-address uncached loads to measure pure per-bank round-trip latency $L_b$. On multi-cluster SoCs and chiplet CPUs where die symmetry leaves controllers equidistant from any single core, it probes from one core per distinct CPU cluster or LLC domain, producing a $D$-dimensional latency vector $\mathbf{L}[b] \in \mathbb{R}^D$ per bank scored by the $L_\infty$ maximum gap across clusters.

\emph{Dual-core streaming bandwidth-contention fallback.} On symmetric single-cluster systems where single-core pairwise and serialized latencies exhibit zero inter-controller skew (such as single-die dual-channel desktops without dual-rank cosets), \dramapp{} automatically invokes dual-core streaming contention probes across two physical cores to expose same-channel bandwidth saturation and feed the same GF(2) subspace solver.

\subsection{Multi-Level Subspace Solver Pipeline}
For each linear region, \dramapp{} decomposes $V_{\mathrm{bank}}$ into the four upper nested tiers ($V_{\mathrm{BG}}, V_{\mathrm{rank}}, V_{\mathrm{subch}}, V_{\mathrm{ch}}$) in five stages.

\emph{Stage~1: Bank Groups ($V_{\mathrm{BG}}$).}
Bank-group discovery exploits the DRAM command-timing penalty between intra-group ($t_{\mathrm{CCD\_L}}$/$t_{\mathrm{RRD\_L}}$) and inter-group ($t_{\mathrm{CCD\_S}}$/$t_{\mathrm{RRD\_S}}$) accesses: every same-group difference $d \in K_{\mathrm{BG}}$ exhibits systematically higher pairwise latency than inter-group differences. To remove per-controller latency offsets on multi-controller systems, \dramapp{} first subtracts per-bank median baselines from $T(a, b)$ before pooling by $d$. It then selects the highest-scoring XOR-closed subspace $K_{\mathrm{BG}}$ that passes conservative separation checks---favoring zero false positives, since a spurious tier corrupts downstream stages whereas a missed tier degrades gracefully to a coarser valid map. Solving for the GF(2) orthogonal complement $V_{\mathrm{BG}} = K_{\mathrm{BG}}^\perp$ then extracts all linear combinations of bank masks that remain invariant across every same-group difference $d \in K_{\mathrm{BG}}$.

\emph{Stage~2: Channels / Memory Controllers ($V_{\mathrm{ch}}$).}
Because memory controllers sit at different physical distances from CPU clusters, serialized single-address latencies $\mathbf{L}[b]$ expose controller identity without pairwise overlap. Operating over the bank-group units from Stage~1, \dramapp{} scores each nonzero XOR difference $d$ by its maximum ($L_\infty$) latency gap across all $D$ probed clusters so that any cluster-to-controller asymmetry breaks die symmetry. Unlike Stage~1, same-controller pairs exhibit \emph{near-zero} gaps while cross-controller pairs stand out; ranking differences by ascending gap yields the largest XOR-closed kernel $K_{\mathrm{ch}}$ (and thus $V_{\mathrm{ch}} = K_{\mathrm{ch}}^\perp$). If all controllers are equidistant from every cluster, Stage~2 abstains and defers to the dual-core bandwidth-contention fallback.

\emph{Stage~3: Controller-Scoped Sub-Channels ($V_{\mathrm{subch}}$).}
Alternating accesses to bank groups on the same sub-channel contend for shared command, address, and data paths, adding a small latency premium over cross-sub-channel pairs. Running Stage~2 first lets \dramapp{} restrict cross-BG comparisons strictly to \emph{same-controller} pairs, preventing inter-controller skew from drowning out this delta and guaranteeing $V_{\mathrm{ch}} \subseteq V_{\mathrm{subch}} \subseteq V_{\mathrm{BG}}$. Within each controller, \dramapp{} normalizes against the lower-quartile cross-BG latency rather than the median so the baseline remains cleanly inside the faster cross-sub-channel pairs, then extracts the highest-scoring XOR-closed kernel $K_{\mathrm{subch}}$ (and $V_{\mathrm{subch}} = K_{\mathrm{subch}}^\perp$).

\emph{Stage~4: Rank Recovery ($V_{\mathrm{rank}}$).}
On dual-rank platforms where cross-rank bus turnaround ($t_{\mathrm{RTRS}}$) exceeds same-rank latency, the slowest pairs lie on \emph{opposite} ranks rather than the same unit. Because every cross-rank difference flips the rank bit (contributing $1$ rather than $0$), the slow set excludes $0$ and is not closed under XOR---XORing any two cross-rank differences cancels the rank flip and lands back in the linear same-rank subspace $K_{\mathrm{rank}}$. Equivalently, the slow differences form a shifted copy of $K_{\mathrm{rank}}$---an \emph{affine coset} $C = \delta \oplus K_{\mathrm{rank}}$ ($0 \notin C$)---so XORing every element of $C$ with a single representative $\delta \in C$ cancels the shift and recovers $K_{\mathrm{rank}} = \{\delta \oplus x : x \in C\}$. Whenever $K_{\mathrm{rank}}$ is XOR-closed and $C$ separates cleanly, \dramapp{} simultaneously recovers the rank subspace $V_{\mathrm{rank}} = K_{\mathrm{rank}}^\perp$ and its enclosing channel/sub-channel tier $(K_{\mathrm{rank}} \cup C)^\perp$.
When $t_{\mathrm{CCD\_L}}$ and $t_{\mathrm{RTRS}}$ overlap on multi-rank DDR4/DDR5, \dramapp{} isolates the faster same-rank, different-BG pairs to separate $V_{\mathrm{BG}}$ and $V_{\mathrm{rank}}$ jointly.

\emph{Stage~5: Nested Basis Construction.}
Finally, after validating strict nesting ($V_{\mathrm{ch}} \subseteq V_{\mathrm{subch}} \subseteq V_{\mathrm{rank}} \subseteq V_{\mathrm{BG}} \subseteq V_{\mathrm{bank}}$), \dramapp{} constructs a top-down minimal-weight nested basis ordered lowest-to-highest:
\[
  \text{functions} = [\underbrace{b_0, \ldots}_{\text{Bank}},\; \underbrace{g_0, \ldots}_{\text{BG}},\; \underbrace{r_0, \ldots}_{\text{Rank}},\; \underbrace{s_0, \ldots}_{\text{Subch}},\; \underbrace{c_0, \ldots}_{\text{Channel}}],
\]
so every upper-tier ID is simply a bit-shift of the local bank index and each tier serializes cleanly into the final map file.
\section{Hardware Case Studies and Recovered Maps}
\label{sec:cases}

We evaluate \dramapp{}~v2.0 across nine diverse hardware platforms (Table~\ref{tab:platforms}) spanning ARM64 (LPDDR4X, LPDDR4, LPDDR5) and x86-64 (DDR4, DDR5) running stock Linux kernels with default CPU frequency scaling, presenting exact recovered maps and validation for each system followed by an end-to-end runtime breakdown (Section~\ref{sec:case_timing}). Every platform is evaluated using a single unified zero-flag invocation (\texttt{measure -f map.txt})---exercising automatic RAM-based mapping-size tuning, automatic bank-count detection (SMBIOS/SPD or PA-stratified timing pilot), L1D-set filtering, automatic hole/offset normalization, automatic asymmetric/modulo-interleaved region fallback, and full multi-level hierarchy recovery in one pass. 

Table~\ref{tab:hier} summarizes the recovered hierarchy metrics across all nine platforms; all figures, recovered maps, and runtime breakdowns derive directly from these archived v2.0 hardware runs. Because per-region verification ($0/N$ errors) proves bank-level equivalence rather than upper-tier labels directly, we corroborate recovered hierarchies via orthogonal checks: 6-core bandwidth scaling (Orin Nano), physical rank-split addresses and JEDEC geometries (Pi~5, TX2, AGX Orin, Ryzen~5 5500, Core~i7-5930K), Sudoku refresh-interval decomposition (Ryzen~9 9900X), and independent DREAMS cross-validation (three x86-64 hosts, Section~\ref{sec:comp}).

\begin{table*}[t]
\centering
\caption{Full Multi-Level DRAM Hierarchy Recovery Across All Nine ARM64 (LPDDR4/4X/5) and x86-64 (DDR4/5) Platforms (\dramapp{}~v2.0, Zero-Flag Defaults)$^\ddagger$}
\label{tab:hier}
\scriptsize
\setlength{\tabcolsep}{3.5pt}
\resizebox{\textwidth}{!}{%
\begin{tabular}{@{}lcccccc@{}}
\toprule
\textbf{Platform} & \textbf{\shortstack{Banks\\(Regions)}} & \textbf{\shortstack{Bank Groups\\(Recovered / Sep.)}} & \textbf{\shortstack{Ranks\\(Recovered / Sep.)}} & \textbf{\shortstack{Sub-Channels\\(Recovered / Sep.)}} & \textbf{\shortstack{Channels / MCs\\(Recovered / Sep.)}} & \textbf{\shortstack{Verified\\Err.}} \\
\midrule
Raspberry Pi~5 (8\,GiB) & 16 (1 reg.) & --- (no BG) & 2 ($+5.2$ vs.\ $+0.0$) & --- (BL16 paired) & 1 (single 32-bit ch) & 0/681 \\
Jetson TX2 (8\,GiB) & 64 (1 reg.) & --- (no BG) & 8 (2/ch; $+49.0$ vs.\ $+24.0$) & --- (BL16 paired) & 4 (gap $33.0$ / $0.0$, coset) & 0/3,172 \\
Jetson Orin Nano (8\,GiB) & 128 (1 reg.) & 32 ($+68.5$ vs.\ $+16.5$, 100\%) & 1 (single-rank) & 8 ($+11.5$ vs.\ $+1.0$) & 4 (gap $15.5$ / $4.0$, 2D) & 0/6,338 \\
AGX Orin 64\,GiB (R0/R1) & 512 (2 reg.) & 64 (93.5\%) / 64 (87.6\%) & 2 (split \texttt{0x880000000}) & 16 / 16 ($+11.5$ vs.\ $+0.2..0.8$) & 8 (gap $25.5..26.8$ / $5.0..8.5$) & 0/25,338 \\
\midrule
Ryzen~9 9900X (DDR5) & 256 (1 reg.) & 64 ($+61.6$ vs.\ $+32.4$, 100\%) & 8 ($+15.7$ vs.\ $+5.3$) & 4 ($+15.7$ vs.\ $+0.3$) & 2 (gap $8.0\text{k}$ / $4.2\text{k}$, RW) & 0/12,357 \\
Ryzen~5 5500 (2R+1R) & 48 (2 reg.) & 8 ($+270$, 91.7\%) / 4 ($+10.2$, 100\%) & 2 ($+891$ vs.\ $+0$) / 1 & --- (DDR4 64-bit) & 2 (\texttt{DA[8]} \texttt{sel}) & 0/2,316 \\
Skylake i5-6500 (3$\times$16G) & 96 (3 reg.\ \texttt{alias}) & 24 (16+8; $+8.3..8.7$, 100\%) & 6 (4+2; $+7.6..8.5$ vs.\ $\le 0.5$) & --- (DDR4 64-bit) & 2 (6-bit XOR \texttt{sel}) & 0/4,713 \\
Core~i7-11700KF (1R+2R) & 96 (2 reg.) & 16 ($+14.2$) / 8 ($+14.6$, 100\%) & 4 ($+13.4$ vs.\ $+1.3$) / 2 (1/ch) & --- (DDR4 64-bit) & 2 (gaps $12.1, 19.9$; 6-bit) & 0/4,677 \\
Core~i7-5930K (3$\times$4G) & 48 (1 reg.) & 12 ($+5.7$ vs.\ $+0.2$, 100\%) & 1 (single-rank) & --- (DDR4 64-bit) & 3 (mod-3, \texttt{raw\_ch}) & 15/2,365$^\dagger$ \\
\bottomrule
\end{tabular}%
}
\vspace{2pt}
\parbox{\textwidth}{\scriptsize\raggedright $^\ddagger$Deltas and gaps are reported in each platform's raw hardware probe timer units (54\,MHz \texttt{cntvct\_el0} ticks on Pi~5; 31.25\,MHz ticks on Tegra/Orin; TSC/probe cycles on x86-64, scaled by per-region inner-loop counts). For BG/Rank/Sub-channel columns, ``$+X$ vs.\ $+Y$'' compares same-tier (or cross-rank) residual latency against other pairs; for Channels/MCs, ``gap $A$ / $B$'' reports minimum inter-controller separation vs.\ maximum within-controller spread (via \texttt{2D} multi-cluster latency on Orin Nano, \texttt{coset} decomposition on TX2, or dual-core \texttt{RW} bandwidth contention on Ryzen~9 9900X). All nine runs execute \texttt{measure -f map.txt} with zero manual flags and achieve 0 bank collisions across all sampled addresses ($^\dagger$15/2,365 [0.63\%] timing outliers on Core~i7-5930K excluded automatically via RANSAC).}
\end{table*}

In the recovered map listings below, each line of space-separated bit indices defines one XOR hash mask over those address bits (ordered from lowest to highest hierarchy tier), while optional section headers and directives specify physical bounds, normalization (\texttt{hole}/\texttt{offset}), modulo interleaving, XOR selectors, and cross-region aliasing.

\subsection{Case Study 1: Raspberry Pi~5 (\texorpdfstring{8\,GiB}{8 GiB}) --- Paired-BL16 LPDDR4X Dual-Rank Baseline}
\label{sec:case_pi5}

Raspberry Pi~5 (Broadcom BCM2712, quad-core Cortex-A76) equips 8\,GiB of LPDDR4X-4267 over a single 32-bit channel. As with LPDDR4, BL16 bursts pair two 16-bit sub-channels in lockstep to deliver 64\,B cache lines, exposing 16 logical banks across two ranks (8 banks/rank, no bank groups).

Even on this minimal single-channel board, flat GF(2) solving leaves bank and rank bits indistinguishable. With zero manual flags, \dramapp{} automatically estimates 16 banks via its timing pilot, recovers all 16 banks with zero mismatches (Table~\ref{tab:hier}), and uses dual-rank affine-coset detection (Stage~4, $t_{\mathrm{RTRS}}$ turnaround) to separate the 4\,GiB rank bit (\texttt{PA[32]}) from the three bank-within-rank bits (\texttt{12}, \texttt{30}, \texttt{31}):

\noindent\begin{minipage}{\columnwidth}
\begin{lstlisting}
# Raspberry Pi 5 (8 GiB LPDDR4X, 16 banks, 2 tiers)
# Bank-within-rank (3 bits)
12
30
31
# Rank (1 bit)
32
\end{lstlisting}
\end{minipage}

\subsection{Case Study 2: NVIDIA Jetson TX2 --- L1D Set-Conflict Filtering and \texorpdfstring{4$\times$32}{4x32}-Bit LPDDR4 Hierarchy}
\label{sec:case_tx2}

NVIDIA Jetson TX2 scales the paired-BL16 dual-rank LPDDR4 architecture from one channel to four: 8\,GiB 128-bit LPDDR4 organized as 4 channels $\times$ 2 ranks/channel $\times$ 8 banks/rank = 64 logical banks. Pinned to Cortex-A57, probes encounter a 32\,KiB 2-way L1D cache ($M_{\mathrm{set}} = \texttt{0x3fc0}$, 16\,KiB set stride) that strongly serializes same-set misses.

\begin{figure*}[t]
\centering
\includegraphics[width=0.92\textwidth]{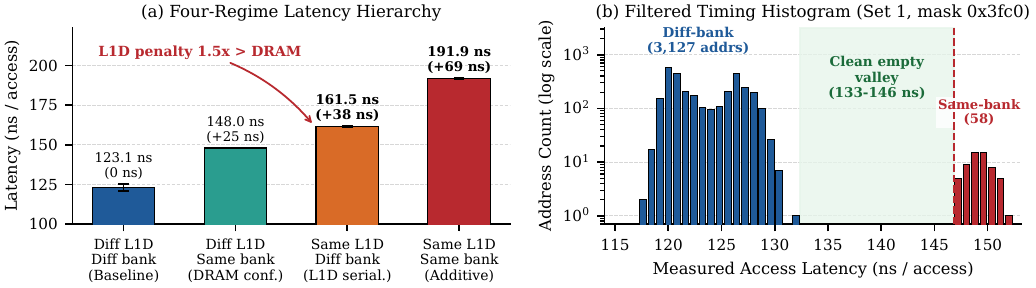}
\caption{NVIDIA Jetson TX2 (Cortex-A57, 32\,KiB 2-way L1D), plotted on a unified ns/access scale: (a)~four-regime latency hierarchy showing same-L1D-set serialization ($+38$\,ns) exceeding true DRAM row conflicts ($+25$\,ns) by $1.5\times$ and stacking additively ($+69$\,ns); (b)~filtered Set-1 timing histogram (\texttt{0x3fc0}, 3,185 samples), yielding a clean 14\,ns empty valley (133--146\,ns) between diff-bank ($\sim$120\,ns) and same-bank ($\sim$150\,ns) peaks.}
\label{fig:tx2_l1d}
\end{figure*}

Figure~\ref{fig:tx2_l1d}(a) quantifies Cortex-A57's four latency regimes: same-L1D-set different-bank pairs incur a $+38$\,ns/access stall---$1.5\times$ larger than a true DRAM row conflict ($+25$\,ns)---and pairs colliding in both L1D and DRAM stack both penalties additively ($+69$\,ns). With L1D filtering disabled, these spurious right-tail spikes stall bank discovery at 36/64 banks and prevent map recovery. Under \dramapp{}~v2.0 defaults, automatic L1D-set filtering restores clean bimodal histograms (Figure~\ref{fig:tx2_l1d}(b)) and recovers all 64 banks with zero errors (Table~\ref{tab:hier}).

TX2 also demonstrates the power of dual-rank affine-coset decomposition when conventional hierarchy signals are absent: its LPDDR4 has no bank groups, and all four channels exhibit virtually identical serialized single-address latencies (1,509--1,511 ticks, $<0.15\%$ spread), so neither Stage-1 BG detection nor latency-skew Stage-2 MC detection fires. Instead, inter-bank probing exposes a clean 8-element cross-rank $t_{\mathrm{RTRS}}$ affine coset above same-rank and cross-channel pairs (Table~\ref{tab:hier}), simultaneously recovering TX2's 3-level hierarchy---4 channels $\times$ 2 ranks $\times$ 8 banks---and isolating \texttt{31 32} (the exact 4\,GiB rank split above TX2's \texttt{0x80000000} DRAM base):

\noindent\begin{minipage}{\columnwidth}
\begin{lstlisting}
# NVIDIA Jetson TX2 (8 GiB LPDDR4, 64 banks, 3 tiers)
# Bank-within-rank (3 bits)
10 11 17 19 21 23 27 28
10 16 17 18 19 25 26 29
11 12 13 14 15 22 26 27 30
# Rank-within-channel (1 bit)
31 32
# Channel / memory controller (2 bits)
11 13 18 19 21 22 24 25 27 28 30 31
10 13 14 17 18 20 21 23 24 26 27 29 30
\end{lstlisting}
\end{minipage}

\subsection{Case Study 3: NVIDIA Jetson Orin Nano --- Full 4-Level LPDDR5 BL32 Hierarchy Discovery}
\label{sec:case_orin_nano}

NVIDIA Jetson Orin Nano (6-core Cortex-A78AE across 2 clusters, 8\,GiB 128-bit LPDDR5-4266) transitions from paired-BL16 LPDDR4 to LPDDR5 BL32, where each 16-bit sub-channel serves a full 64\,B cache line independently: 4 memory controllers $\times$ 2 sub-channels $\times$ 1 rank $\times$ 4 BGs $\times$ 4 banks = 128 banks in one contiguous region starting at \texttt{0x80000000}.

\begin{figure*}[t]
\centering
\includegraphics[width=0.92\textwidth]{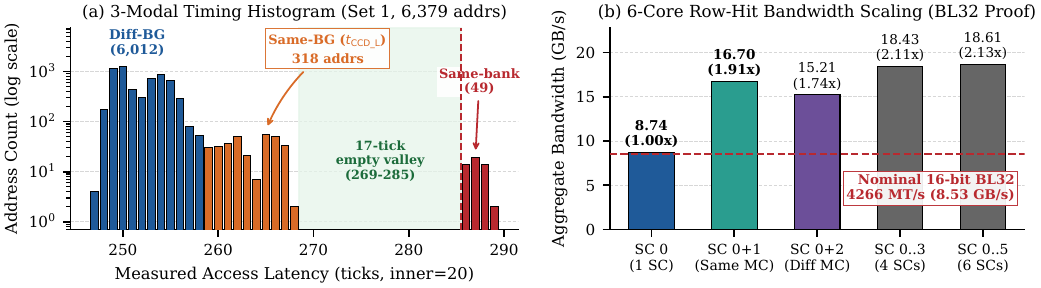}
\caption{NVIDIA Jetson Orin Nano (8\,GiB LPDDR5-4266): (a)~real measured 3-modal Set-1 timing histogram (6,379 addresses, $\text{inner}=20$), revealing diff-BG (6,012), same-BG $t_{\mathrm{CCD\_L}}$ (318), a 17-tick empty valley (269--285), and same-bank row-conflict (49) clusters; (b)~6-core row-hit bandwidth scaling across sibling sub-channels of the same MC (\texttt{SC 0} vs.\ \texttt{SC 0+1}: $8.74 \to 16.70$\,GB/s, $1.91\times$), confirming independent 16-bit BL32 sub-channels rather than a paired 32-bit dual-rank bus.}
\label{fig:orin_nano}
\end{figure*}

Figure~\ref{fig:orin_nano}(a) shows the clean three-modal timing distribution separating different-BG, same-BG ($t_{\mathrm{CCD\_L}}$), and same-bank row-conflict accesses. Combining automatic bank-count estimation, additive baseline normalization, and 2-cluster serialized probing, \dramapp{} recovers all 128 banks with zero mismatches and decomposes all four nested tiers (Table~\ref{tab:hier}), producing contiguous bit-shift IDs ($\text{BG}_0 = [0..3]$, $\text{SC}_0 = [0..15]$, $\text{Ch}_0 = [0..31]$):

\noindent\begin{minipage}{\columnwidth}
\begin{lstlisting}
# NVIDIA Jetson Orin Nano (8 GiB LPDDR5, 128 banks)
# Bank-within-BG (2 bits)
11 17 19 25 27 28 31
9 12 22 23 24 31 33
# BG-within-subchannel (2 bits)
9 12 15 19 20 23 25 28 32
9 12 13 14 17 21 26 30 33
# Subchannel-within-channel (1 bit)
11 14 17 18 20 21 22 25 26 27 29
# Channel / memory controller (2 bits)
10 13 15 18 21 22 23 25 27 30 31
9 12 14 16 17 18 19 22 24 27 28 29 31
\end{lstlisting}
\end{minipage}

Disabling hierarchy recovery (\texttt{-H}) highlights the need for nested subspace decomposition: flat minimum-weight compaction emits 7 cross-tier masks (weights 7--9), \emph{none} in the 5D bank-group subspace $V_{\mathrm{BG}}$ (minimum weights 9--11), scattering sibling banks across non-contiguous IDs (e.g., $\text{BG}_0 = \{0, 53, 74, 127\}$). To confirm that the eight 16-bank units are independent 16-bit BL32 sub-channels rather than paired dual-rank channels, Figure~\ref{fig:orin_nano}(b) measures 6-core row-hit bandwidth: \texttt{SC~0} alone saturates the nominal 16-bit 4266\,MT/s ceiling (8.74 vs.\ 8.53\,GB/s, with minor L2/L3 reuse), while sibling sub-channels \texttt{SC~0 + SC~1} on the \emph{same} controller nearly double throughput to 16.70\,GB/s ($1.91\times$).

\subsection{Case Study 4: NVIDIA Jetson AGX Orin (\texorpdfstring{64\,GiB}{64 GiB}) --- 512-Bank / 8-MC Scale and RTAS~'26 Reconciliation}
\label{sec:case_agx}

NVIDIA Jetson AGX Orin (64\,GiB 256-bit LPDDR5, 12-core Cortex-A78AE across 3 clusters) scales the Orin design to 8 memory controllers $\times$ 2 16-bit BL32 sub-channels $\times$ 2 ranks (32\,GiB/rank) $\times$ 4 BGs $\times$ 4 banks = 512 physical banks.

\begin{figure*}[t]
\centering
\includegraphics[width=0.92\textwidth]{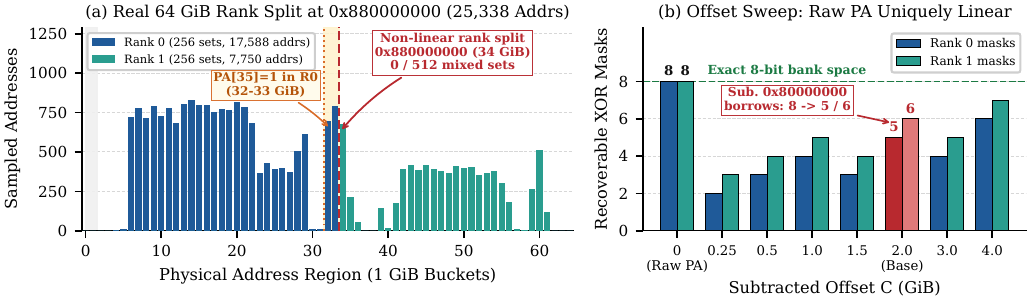}
\caption{NVIDIA Jetson AGX Orin 64\,GiB (512 banks, 25,338 addresses): (a)~real 1\,GiB-bucket physical address distribution showing zero mixed sets across the non-linear offset rank split at \texttt{0x880000000} (34\,GiB), with $\PA[35]=1$ active inside Rank~0 (32--33\,GiB); (b)~empirical GF(2) sweep over subtracted offsets $C$, proving raw $\PA$ ($C=0$) uniquely yields all 8 independent XOR masks (256 banks/rank), whereas subtracting the 2\,GiB DRAM base (\texttt{0x80000000}) reduces the recoverable masks from 8 to 5/6 via binary borrows.}
\label{fig:agx_64gb}
\end{figure*}

Because DRAM begins at \texttt{0x80000000} (2\,GiB), the 32\,GiB/rank boundary falls at \texttt{0x880000000} (34\,GiB), governed by the non-linear comparator $\mathrm{rank}(a) = ((a - \texttt{0x80000000}) \gg 35) \mathbin{\&} 1$. Interestingly, unlike x86 PCI-hole systems (Section~\ref{sec:holes}), subtracting the 2\,GiB DRAM base does \emph{not} linearize the bank hashes: Figure~\ref{fig:agx_64gb}(b) sweeps $(a - C)$ directly on our 512-bank dataset, proving that raw $\PA$ ($C = 0$) is the unique offset yielding all 8 XOR masks per rank, whereas subtracting \texttt{0x80000000} injects binary borrows that collapse the recoverable masks to 5 (Rank~0) and 6 (Rank~1). AGX Orin thus pairs a non-linear offset rank comparator with raw-$\PA$ linear bank hashing.

When single-region solving fails across \texttt{0x880000000}, \dramapp{} automatically partitions all 256 Rank~0 and 256 Rank~1 sets with zero mixed sets (Figure~\ref{fig:agx_64gb}(a)) and zero verification errors (Table~\ref{tab:hier}). Using anchor-scoped BG, 3-cluster serialized MC, and controller-scoped sub-channel probing (Section~\ref{sec:hier}), both Rank~0 and Rank~1 recover all four nested tiers (64 BGs, 16 SCs, 8 MCs) with identical aligned bases across \texttt{PA[0..34]} (within the 42\,GiB pool, \texttt{PA[35]=1} is constant in Rank~1 and omitted locally):

\noindent\begin{minipage}{\columnwidth}
\begin{lstlisting}
# NVIDIA Jetson AGX Orin 64 GiB (LPDDR5, 512 banks)
# Rank 0: [0x0-0x87fffffff] (256 sets)
# Rank 1: [0x880000000-0xffffffffffffffff] (256 sets)
# Bank-within-BG (2 bits)
11 14 16 20 21 22 33
10 11 12 17 19 20 23 32
# BG-within-subchannel (2 bits)
9 11 13 14 16 17 18 20 32 34
10 13 16 17 20 23 24 32 33 35     # bit 35 const in R1
# Subchannel-within-channel (1 bit)
9 11 12 16 19 23 27 28
# Channel / memory controller (3 bits)
12 13 18 22 25 29 30 31
10 13 15 18 19 20 21 25 26 28 30
9 12 14 16 17 18 19 21 23 24 25 26 29
\end{lstlisting}
\end{minipage}

\emph{Reconciling with our prior RTAS~'26 AGX Orin map~\cite{sullivan2026rtas}:} Our earlier paper reported 256 flat banks on AGX Orin spanning the exact same 8D subspace as Rank~0 above. Three factors explain why that map missed Rank~1 and the hierarchy: (1)~allocating $<50\%$ of RAM backed the entire buffer inside Rank~0 (still reaching 32--33\,GiB so $\PA[35]$ varied); (2)~initial \dramapp{} assumed one global GF(2) space, which breaks across the non-linear offset split at \texttt{0x880000000}; and (3)~flat minimum-weight compaction scrambled all but two upper-tier masks (\texttt{12 13 18 22 25 29 30 31} $\in V_{\mathrm{ch}}$ and \texttt{9 11 12 16 19 23 27 28} $\in V_{\mathrm{subch}}$). \dramapp{}~v2.0 closes all three gaps automatically.

\subsection{Case Study 5: AMD Ryzen~9 9900X --- PCI/MMIO Offset Normalization and Complete 5-Level DDR5 Hierarchy}
\label{sec:case_ryzen}

\begin{figure*}[t]
\centering
\includegraphics[width=0.88\textwidth]{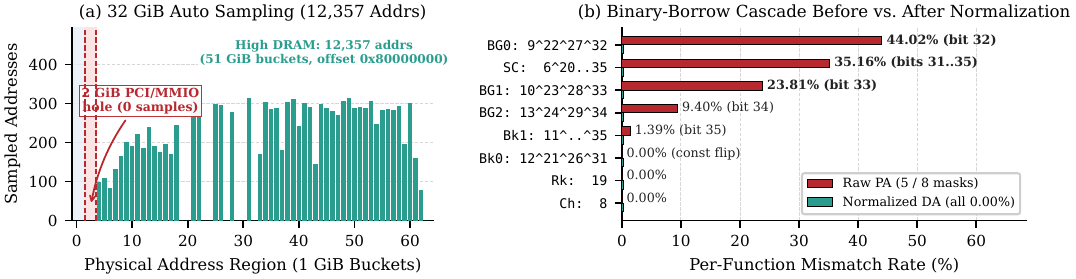}
\caption{AMD Ryzen~9 9900X (64\,GiB DDR5, 256 banks): (a)~32\,GiB auto-tuned sampling across 51 1\,GiB buckets (12,357 addrs) above the empty 2\,GiB PCI/MMIO hole (\texttt{offset 0x80000000}); (b)~raw-$\PA$ binary-borrow mismatch rates (44.02\% BG0 bit~32, 35.16\% SC bits 20..35, 1.39\% Bk1 bit~35; Bk0 stays 0.00\% via constant bit-31 flip above 4\,GiB) vs.\ 0.00\% across all eight functions after normalization.}
\label{fig:ryzen_pci}
\end{figure*}

AMD Ryzen~9 9900X (Zen~5, 12 cores across 2 CCDs/LLC domains) equips 64\,GiB DDR5 (2$\times$32\,GiB dual-rank), exposing all five DRAM hierarchy levels: 2 channels $\times$ 2 independent 32-bit sub-channels $\times$ 2 ranks $\times$ 8 BGs $\times$ 4 banks = 256 banks. Firmware carves out a 2\,GiB PCI/MMIO hole at \texttt{0x80000000--0xffffffff}, remapping 62\,GiB of RAM above 4\,GiB (Figure~\ref{fig:pci_hole}).

Although pairwise probing isolates all 256 banks cleanly across high DRAM (Figure~\ref{fig:ryzen_pci}(a)), raw-$\PA$ GF(2) solving fails because the memory controller subtracts the 2\,GiB hole ($2^{31}$) before applying its XOR hashes. Subtracting $2^{31}$ from any address above 4\,GiB flips bit~31 uniformly, but triggers a cascading binary borrow into bits 32--35 whenever $\PA[31] = 0$---roughly half of all addresses. This borrow corrupts 50.9\% of bank labels under raw $\PA$ and collapses the recoverable raw-$\PA$ GF(2) nullspace from 8 masks (256 banks) down to 5 (32 banks): although only three individual hardware masks (\texttt{Ch}, \texttt{Rk}, \texttt{Bk0}) remain error-free (Figure~\ref{fig:ryzen_pci}(b)), two linear combinations also survive in raw $\PA$ (\texttt{BG0} compensated by \texttt{PA[31]}, since $\DA[32] = 1 \oplus \PA[31] \oplus \PA[32]$, plus a combined parity canceling upper borrows across bits 33--35).

With zero manual flags, \dramapp{} automatically discovers \texttt{offset 0x80000000} over high DRAM above 4\,GiB (runs whose buffer also reaches low DRAM below 2\,GiB emit the equivalent \texttt{hole} directive), eliminates all mismatches (Table~\ref{tab:hier}), and recovers the complete five-level DDR5 hierarchy in one pass---exposing Zen~5's clean architectural mapping from \texttt{DA[6]} to \texttt{DA[35]}, including the weight-17 sub-channel hash that folds all upper row bits into \texttt{DA[6]}:

\noindent\begin{minipage}{\columnwidth}
\begin{lstlisting}
# AMD Ryzen 9 9900X (64 GiB DDR5, 256 banks, FULL 5 tiers)
[0x100000000-0xffffffffffffffff]
offset 0x80000000
# Bank-within-BG (2 bits)
12 21 26 31
11 20 25 30 35
# BG-within-rank (3 bits)
9 22 27 32
10 23 28 33
13 24 29 34
# Rank-within-subchannel (1 bit)
19
# Subchannel-within-channel (1 bit)
6 20 21 22 23 24 25 26 27 28 29 30 31 32 33 34 35
# Channel / memory controller (1 bit)
8
\end{lstlisting}
\end{minipage}

\subsection{Case Study 6: AMD Ryzen~5 5500 (2R+1R DIMMs + PCI Hole) --- Asymmetric Ranks Across a \texorpdfstring{1\,GiB}{1 GiB} MMIO Hole}
\label{sec:case_ryzen5}

AMD Ryzen~5 5500 (Zen~3) pairs two equal-capacity but rank-asymmetric DDR4 DIMMs (1$\times$8\,GiB 2R + 1$\times$8\,GiB 1R, 48 banks total: 32 on Channel~0, 16 on Channel~1) interleaved via \texttt{DA[8]} across a 1\,GiB PCI/MMIO hole at \texttt{0xc0000000--0xffffffff} (Figure~\ref{fig:asym_x86}(a)).

This setup creates a compound failure mode that tests multi-region partitioning, zero-fragmentation backtracking, and hole normalization simultaneously. Global GF(2) solving fails because the two channels have unequal bank counts ($32 \neq 16$). Even within dual-rank Channel~0 alone, the 1\,GiB PCI hole shifts the normalized 8\,GiB rank split (\texttt{DA[33]}) to 9\,GiB (\texttt{0x240000000}) in raw $\PA$, corrupting 7.2\% of Channel~0's addresses and collapsing its recoverable raw-$\PA$ masks from 5 to 4. Crucially, splitting naively at the 9\,GiB physical boundary first would tear all 16 single-rank Channel~1 banks in half, fragmenting 48 physical banks into 64 IDs.

\dramapp{}'s zero-fragmentation backtracking instead splits on channel selector \texttt{DA[8]} first, producing two regions with zero fragmentation ($32 + 16 = 48$ banks, 0 verification errors). Inside Region~0 (2R), automatic gap discovery recovers \texttt{hole 0xc0000000-0xffffffff}, linearizing rank bit \texttt{DA[33]} and recovering 8 BGs and 2 ranks (Table~\ref{tab:hier}). Inside Region~1 (1R), all active bank and BG bits (\texttt{14..17}) lie below the 1\,GiB hole and recover directly without normalization:

\begin{lstlisting}
# AMD Ryzen 5 5500 (1x8G 2R + 1x8G 1R DDR4, 48 banks)
[0x0-0xffffffffffffffff]        # Reg 0: Ch 0 (2R, 32 banks)
hole 0xc0000000-0xffffffff
selector 0 8
# Bank-within-BG (2 bits)
14
15
# BG-within-rank (2 bits)
16
17
# Rank (1 bit)
33

[0x0-0xffffffffffffffff]        # Reg 1: Ch 1 (1R, 16 banks)
selector 1 8
# Bank-within-BG (2 bits)
14
15
# Bank-group (2 bits)
16
17
\end{lstlisting}

\subsection{Case Study 7: Intel Core~i5-6500 (Skylake, \texorpdfstring{3$\times$16\,GiB}{3x16 GiB}) --- Asymmetric Flex Memory with Per-Region Hierarchy}
\label{sec:case_skylake}

\begin{figure*}[t]
\centering
\includegraphics[width=0.92\textwidth]{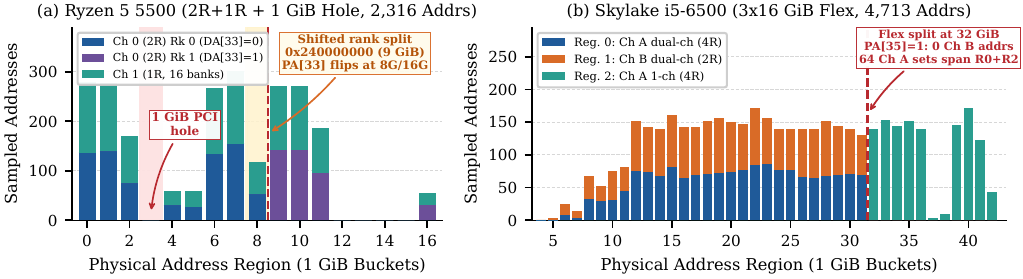}
\caption{Asymmetric x86-64 case studies: (a)~AMD Ryzen~5 5500 (1$\times$8\,GiB 2R + 1$\times$8\,GiB 1R DDR4, 2,316 addrs) showing the 1\,GiB PCI/MMIO hole (\texttt{0xc0000000--0xffffffff}) shifting the 2R Channel~0 rank boundary from 8\,GiB (\texttt{DA[33]}) to 9\,GiB (\texttt{0x240000000} in raw $\PA$); (b)~Intel Core~i5-6500 (Skylake, 3$\times$16\,GiB DDR4 Flex Memory, 4,713 addrs) showing 50/50 dual-channel interleaving below 32\,GiB (\texttt{PA[35]=0}) and single-channel Channel~A exclusively above 32\,GiB (\texttt{PA[35]=1}), with all 64 Channel~A bank sets spanning Regions~0 and~2.}
\label{fig:asym_x86}
\end{figure*}

Intel Core~i5-6500 (Skylake) equips 3$\times$16\,GiB 2R DDR4 DIMMs (96 banks total: 64 on Channel~A, 32 on Channel~B), activating Intel Flex Memory: the lower 32\,GiB (\texttt{PA[35]=0}) interleaves dual-channel via a 6-bit hashed XOR channel selector, while the upper 16\,GiB (\texttt{PA[35]=1}) falls back to single-channel addressing on Channel~A (Figure~\ref{fig:asym_x86}(b)).

Because Skylake mixes three addressing regimes (dual-channel 4R, dual-channel 2R, and single-channel 4R) with all 64 Channel~A banks spanning 32\,GiB, global GF(2) recovers zero valid masks. \dramapp{}'s multi-region solver locates the 32\,GiB Flex boundary (\texttt{PA[35]}), extracts the 6-bit hashed channel selector (\texttt{8 9 12 13 18 19}) from the same-bank nullspace, recovers the 3-level DDR4 hierarchy ($\text{Bank} \subset \text{BG} \subset \text{Rank}$) on Channel~A (16 BGs, 4 ranks) and Channel~B (8 BGs, 2 ranks; Table~\ref{tab:hier}), and unifies Region~2 with Region~0 via \texttt{alias 0} across all 64 spanning Channel~A sets---yielding exact contiguous IDs for all 96 banks (\texttt{0--95}), 24 BGs (\texttt{0--23}), and 6 ranks (\texttt{0--5}) with zero errors while skipping redundant Region~2 hierarchy probing. Notably, transitioning Channel~A from dual-channel (Region~0) to single-channel (Region~2) drops one interleaving bit and shifts every Bank, BG, and Rank XOR pair down by exactly one bit:

\begin{lstlisting}
# Intel Core i5-6500 (Skylake, 3x16 GiB Flex, 96 banks)
[0x0-0xffffffffffffffff]        # Reg 0: Ch A <32G (4R, 64 bk)
selector 0 35
selector 0 8 9 12 13 18 19
# Bank-within-BG (2 bits)
17 22
19 24
# BG-within-rank (2 bits)
7 14
15 20
# Rank (2 bits)
16 21
18 23
[0x0-0xffffffffffffffff]        # Reg 1: Ch B <32G (2R, 32 bk)
selector 0 35
selector 1 8 9 12 13 18 19
# Bank-within-BG (2 bits)
17 21
18 22
# BG-within-rank (2 bits)
7 14
15 19
# Rank (1 bit)
16 20
[0x0-0xffffffffffffffff]        # Reg 2: Ch A >=32G (4R, aliased)
alias 0
selector 1 35
# Bank-within-BG (2 bits)
16 21
18 23
# BG-within-rank (2 bits)
6 13
14 19
# Rank (2 bits)
15 20
17 22
\end{lstlisting}

\subsection{Case Study 8: Intel Core~i7-11700KF (Rocket Lake, \texorpdfstring{64\,GiB}{64 GiB}) --- 4-DIMM Asymmetric 1R+2R DDR4 with Hashed DIMM Selector}
\label{sec:case_rkl}

Intel Core~i7-11700KF (Rocket Lake) pairs two 16\,GiB single-rank DIMMs with two 16\,GiB dual-rank DIMMs across two channels (64\,GiB total, 96 banks). Unlike Ryzen~5 5500's single-bit channel split, here both channels are symmetric while the two DIMM slots per channel have unequal rank counts. \dramapp{} automatically discovers the 2-bit hashed XOR DIMM selector (\texttt{18 23}) from the same-bank nullspace, partitioning the 64-bank dual-rank pair from the 32-bank single-rank pair with zero mismatches and recovering the full 4-tier hierarchy on Region~0 (16 BGs, 4 ranks, 2 channels) and 3-tier hierarchy on Region~1 (8 BGs, 2 channels; Table~\ref{tab:hier}):

\begin{lstlisting}
# Intel Core i7-11700KF (2x16G 1R + 2x16G 2R DDR4, 96 bk)
[0x0-0xffffffffffffffff]        # Reg 0: 2R (64 bk, 4 tiers)
selector 0 18 23
# Bank-within-BG (2 bits)
17 22 25 28 31 34 36
19 24 26 29 32 35 36
# BG-within-rank (2 bits)
6 14
15 20 27 30 33
# Rank-within-channel (1 bit)
16 21
# Channel / memory controller (1 bit)
8 9 12 13 18 19

[0x0-0xffffffffffffffff]        # Reg 1: 1R (32 bk, 3 tiers)
selector 1 18 23
# Bank-within-BG (2 bits)
16 21 25 28 31 34 36
17 22 26 29 32 35 36
# BG-within-channel (2 bits)
6 14
15 20 27 30 33
# Channel / memory controller (1 bit)
8 9 12 13 18 19
\end{lstlisting}

\subsection{Case Study 9: Intel Core~i7-5930K (Haswell-E, \texorpdfstring{12\,GiB}{12 GiB}) --- 3-Way Modulo Channel Interleaving Across a \texorpdfstring{1\,GiB}{1 GiB} PCI Hole}
\label{sec:case_x99}

\begin{table*}[t]
\centering
\caption{End-to-End Live Execution Time Breakdown Across All Nine Platforms in Table~\ref{tab:platforms} (\dramapp{}~v2.0, Zero Manual Flags)$^*$}
\label{tab:timing}
\scriptsize
\setlength{\tabcolsep}{4.5pt}
\begin{tabular*}{\textwidth}{@{\extracolsep{\fill}}lrrrrrrrr@{}}
\toprule
\textbf{Platform (ISA)} & \textbf{Banks} & \textbf{Auto Pool} & \textbf{Setup (s)} & \textbf{Pilot (s)} & \textbf{Probing (s)} & \textbf{GF(2) Solve (s)} & \textbf{Hierarchy (s)} & \textbf{End-to-End (s)} \\
\midrule
Raspberry Pi~5 (ARM64) & 16 & 5.5\,GiB & 0.969 & 0.154 & 0.096 & 0.000 & 0.188 & \textbf{1.408} \\
NVIDIA TX2 (ARM64) & 64 & 5.0\,GiB & 1.153 & 0.505 & 1.940 & 0.002 & 0.456 & \textbf{4.062} \\
NVIDIA Orin Nano (ARM64) & 128 & 4.75\,GiB & 0.973 & 2.674 & 11.448 & 0.003 & 2.551 & \textbf{17.671} \\
NVIDIA AGX Orin 64\,GiB (ARM64) & 512 & 42\,GiB & 2.859 & 9.748 & 166.767 & 9.989 & 7.469 & \textbf{196.854} \\
\midrule
AMD Ryzen~9 9900X (x86-64) & 256 & 32\,GiB & 2.607 & --- & 7.622 & 0.171 & 3.083 & \textbf{13.486} \\
AMD Ryzen~5 5500 (x86-64) & 48 & 7.75\,GiB & 2.745 & --- & 0.279 & 0.364 & 0.590 & \textbf{4.493} \\
Intel Core~i5-6500 (x86-64) & 96 & 34\,GiB & 6.721 & --- & 1.683 & 1.144 & 2.822 & \textbf{12.677} \\
Intel Core~i7-11700KF (x86-64) & 96 & 45\,GiB & 6.632 & --- & 1.083 & 0.716 & 3.787 & \textbf{12.724} \\
Intel Core~i7-5930K (x86-64) & 48 & 7.5\,GiB & 1.664 & --- & 0.265 & 0.030 & 0.738 & \textbf{2.703} \\
\bottomrule
\end{tabular*}
\vspace{2pt}
\parbox{\textwidth}{\scriptsize\raggedright $^*$Measured with \dramapp{}~v2.0 zero-flag defaults (\texttt{measure -f map.txt}): automatic RAM-based pool sizing (\textbf{Auto Pool}), automatic bank-count detection, L1D-set filtering, \texttt{cntfrq\_el0}-tuned ARM64 loops, automatic asymmetric/hole/modulo recovery, and full hierarchy detection. \textbf{Pilot} runs automatically only when hardware bank-count metadata (SMBIOS/SPD/EDAC) is unavailable (all four ARM64 platforms). \textbf{End-to-End} reports total wall-clock execution time, including minor overhead outside the five timed stages (e.g., SMBIOS/SPD lookup on x86-64, verification summary, and writing \texttt{map.txt}).}
\end{table*}

Intel Core~i7-5930K (Haswell-E, Gigabyte X99 quad-channel IMC) populated with three 4\,GiB single-rank DDR4 DIMMs across three separate channels (12\,GiB total, 48 banks: 3 channels $\times$ 4 BGs $\times$ 4 banks) contrasts sharply with Skylake's 3-DIMM Flex Memory. Rather than interleaving two channels and falling back to a single-channel tail, Haswell-E enables native \emph{3-way 64\,B modulo channel interleaving} across both low RAM (below a 1\,GiB PCI/MMIO hole at \texttt{0xc0000000--0xffffffff}) and high RAM (4--13\,GiB). Because integer division by~3 propagates carries across all bits of $\PA$, raw-$\PA$ GF(2) analysis collapses completely to a 0-dimensional nullspace (0/29 varying bits). Moreover, because $1\,\text{GiB} / 64\,\text{B} \equiv 1 \pmod{3}$, subtracting the 1\,GiB PCI hole before computing $\bmod\,3$ would shift the channel index above 4\,GiB. Instead, Haswell-E's memory controller selects the channel directly from raw $\PA$ ($\mathrm{ch} = (\PA \gg 6) \bmod 3$) and subtracts the 1\,GiB hole only before dividing by~3 to form $\CA$~\cite{intel_hsw_vol2,linux_sb_edac}.

With zero manual flags, \dramapp{} auto-detects 48 banks via SMBIOS, automatically discovers both the 1\,GiB PCI hole (\texttt{hole 0xc0000000-0xffffffff}) and raw-$\PA$ 3-way channel interleaving (\texttt{interleave 3 6 0x0 raw\_ch}) in a single unified region in 30\,ms (\texttt{gf2\_solve = 0.030\,s}), rejects in-hole MMIO addresses, recovers all 48 unified global bank IDs (\texttt{0--47}) with zero bank collisions (excluding 15/2,365 [0.63\%] timing outliers via deterministic RANSAC), and recovers all 12 bank groups ($+5.7$ vs.\ $+0.2$, 100\% pair separation; Table~\ref{tab:hier}) in 2.70\,s end-to-end:

\noindent\begin{minipage}{\columnwidth}
\begin{lstlisting}
# Intel Core i7-5930K (3x4 GiB 1R DDR4, 3-ch mod, 48 bk)
[0x0-0xffffffffffffffff]
hole 0xc0000000-0xffffffff
interleave 3 6 0x0 raw_ch
# Bank-within-BG (2 bits)
18 22
19 23
# Bank-group (2 bits)
6 20
17 21
\end{lstlisting}
\end{minipage}

\subsection{End-to-End Runtime and Phase Breakdown}
\label{sec:case_timing}

Table~\ref{tab:timing} summarizes live end-to-end execution times across all nine zero-flag runs. Eight of the nine platforms---spanning 16 to 256 banks, including five-tier DDR5 on Ryzen~9 9900X, three-region Flex Memory on Skylake, and 3-way modulo interleaving on Core~i7-5930K---complete full reverse engineering in 1.4--17.7\,s, while 512-bank AGX Orin finishes in 196.9\,s ($\approx 3.3$\,min).

The primary bottleneck shifts cleanly with bank count and timer resolution. On 48--96-bank x86-64 hosts, probing finishes in under 2\,s while pool allocation and \texttt{pagemap} setup account for 52--64\% of runtime. By contrast, on 128--512-bank ARM64 SoCs, $O(B^2)$ pairwise probing amplified for the 31.25\,MHz \texttt{cntvct\_el0} timer dominates (65--85\% of runtime), whereas 256-bank Ryzen~9 9900X probes in under 8\,s thanks to GHz-rate \texttt{rdtsc}.

Note that this $O(B^2)$ probing cost is specific to exhaustive zero-flag clustering: because GF(2) solving requires far fewer than all $B$ bank sets to determine the exact XOR mapping, \dramapp{} also supports an \emph{early-quit} option (e.g., stopping after probing a subset of banks such as \texttt{-q 128} on 512-bank AGX Orin) to significantly reduce probing time while still recovering the complete full-hierarchy mapping.

All remaining stages stay lightweight across every topology. When SMBIOS/SPD metadata is absent on ARM64, the automatic bank-count pilot adds at most 9.7\,s (5.0\% on AGX Orin). GF(2) solving takes $\le 30$\,ms on uniform and 3-way interleaved maps, $\le 9.0\%$ of runtime on multi-region x86-64 systems, and 5.1\% on 512-bank AGX Orin. Finally, full multi-level hierarchy recovery finishes in 0.2--7.5\,s across all nine platforms (3.8\% on 512-bank AGX Orin), validating Section~\ref{sec:hier}'s two-stage anchor-scoped probing.

\section{Comparison Against Prior Work}
\label{sec:comp}

This section compares \dramapp{}~(v2.0) against state-of-the-art DRAM reverse-engineering tools. We first contrast architectural capabilities across eight prior tools, then present empirical head-to-head evaluations against Knock-Knock~\cite{plin2026knockknock} (cross-architecture GF(2) solving), Sudoku~\cite{wi2025sudoku} (x86-64 hierarchy decomposition), and DREAMS~\cite{fiedler2027dreams} (asymmetric x86-64 recovery).

\begin{table*}[ht]
\centering
\caption{Capability Comparison of Software DRAM Address-Mapping Reverse-Engineering Tools}
\label{tab:comparison}
\scriptsize
\setlength{\tabcolsep}{2.6pt}
\resizebox{\textwidth}{!}{%
\begin{tabular}{@{}llccccccc@{}}
\toprule
\textbf{Tool (Venue / Year)} & \textbf{Target ISA} & \textbf{\shortstack{Pure Timing\\(No SPD/PMU)}} & \textbf{\shortstack{Solver\\Class}} & \textbf{\shortstack{L1D\\Filter}} & \textbf{\shortstack{Hierarchy\\Tiers}} & \textbf{\shortstack{Asym. / $N$-way\\ / Flex / Reg.}} & \textbf{\shortstack{Auto PCI\\Hole/Off.}} & \textbf{\shortstack{Outlier\\RANSAC}} \\
\midrule
\drama{} (USENIX Sec '16)~\cite{pessl2016drama} & x86 (Intel) & \cmark & Exp.\ search & \xmark & Bank & \xmark & \xmark & \xmark \\
DRAMDig (DAC '20)~\cite{wang2020dramdig} & x86 (Intel) & \xmark{} (SPD) & Knowledge & \xmark & Bk/Row/Col & \xmark & \xmark & \xmark \\
reMap (MASCOTS '20)~\cite{helm2020reliable} & x86 (Intel) & \xmark{} (PMU) & PMU-guided & \xmark & Ch/Rk/BG/Bk & \xmark & \xmark & \xmark \\
AMDRE (DRAMSec '23)~\cite{heckel2023amdre} & x86 (AMD) & \cmark & Linear XOR & \xmark & Bank & \xmark & \xmark & \xmark \\
ZenHammer/DARE (USENIX Sec '24)~\cite{jattke2024zenhammer} & x86 (AMD Zen) & \cmark & Zen lin/nonlin & \xmark & Bank/Row & \xmark & \pmark{} (AMD) & \pmark \\
Sudoku (DRAMSec '25)~\cite{wi2025sudoku} & x86 (Intel/AMD) & \cmark & Time+Ref & \xmark & Ch/SC/Rk/BG/Bk/Row/Col & \xmark & \xmark & \pmark \\
Knock-Knock (uASC '26)~\cite{plin2026knockknock} & x86, ARM64, PWR & \cmark & Poly.\ GF(2) & \xmark & Bank/Row & \xmark & \xmark & \pmark \\
DREAMS (NDSS '27)~\cite{fiedler2027dreams} & x86 (Intel/AMD) & \pmark{} (PTEd.) & Toggle+Z3 & \xmark & Bank & \pmark{} (2-ch) & \pmark{} (iomem) & \pmark \\
\midrule
\textbf{\dramapp{} v2.0 (This Work)} & \textbf{x86 (Intel/AMD), ARM64} & \textbf{\cmark}$^*$ & \textbf{Poly.\ GF(2)} & \textbf{\cmark} & \textbf{Ch/SC/Rk/BG/Bk (+Row/Col$^\dagger$)} & \textbf{\cmark} & \textbf{\cmark} & \textbf{\cmark} \\
\bottomrule
\end{tabular}%
}
\vspace{2pt}
\parbox{\textwidth}{\scriptsize\raggedright $^*$All address-function and hierarchy recovery in \dramapp{} is purely timing-based in user space with zero kernel modules (using standard root \texttt{/proc/self/pagemap} lookup); expected bank counts use optional SMBIOS/SPD/EDAC metadata when present and fall back automatically to a pure-timing PA-stratified pilot probe otherwise (whereas DREAMS requires the out-of-tree \texttt{PTEditor} kernel module with Secure Boot disabled plus \texttt{dmidecode}/\texttt{/proc/iomem}). $^\dagger$Bank and upper-hierarchy tiers are recovered and evaluated by \texttt{measure} in Section~\ref{sec:cases}; row and column bit masks are inferred by \dramapp{}~v2.0's companion \texttt{row\_size} utility (not evaluated here).}
\end{table*}

\subsection{Capability Comparison}
Table~\ref{tab:comparison} compares \dramapp{}~(v2.0) against eight prior DRAM reverse-engineering tools across architecture portability, hardware prerequisites, solver scalability, and advanced addressing capabilities. Among hardware-assisted Intel-only tools, DRAMDig~\cite{wang2020dramdig} requires reading DIMM SPD EEPROMs over I2C (\texttt{ee1004}) for non-ECC DDR3/DDR4 systems, while reMap~\cite{helm2020reliable} relies on Intel-specific integrated memory controller (IMC) performance counters; neither generalizes to AMD, ARM64 SoCs, or pure black-box timing. Among vendor-specific software timing tools, classic \drama{}~\cite{pessl2016drama} pioneered row-conflict probing on Intel x86-64 using exponential brute-force XOR enumeration, whereas AMDRE~\cite{heckel2023amdre} and ZenHammer/DARE~\cite{jattke2024zenhammer} extended timing recovery to AMD Zen DDR4/DDR5 (with DARE compensating AMD physical offsets and non-linear Zen functions), but remain x86-64 AMD-specific without full five-level hierarchy recovery or general multi-region asymmetric DIMM support.

Three recent systems represent the closest peers along orthogonal axes. Sudoku~\cite{wi2025sudoku} advances component-level hierarchy decomposition by combining row-conflict, refresh-interval, and consecutive-access timing to separate channels (including DDR5 sub-channels), ranks/DIMMs, bank groups, and banks while identifying row and column bits on Intel and AMD x86-64 DDR4/DDR5 (with its extended journal version~\cite{wi2026sudoku} further adding bandwidth-based channel isolation and configuration analysis). However, Sudoku targets symmetric x86-64 configurations and does not address ARM64/LPDDR5, L1D-set conflict filtering, asymmetric/non-power-of-two DIMM topologies, or automatic PCI/MMIO hole normalization. Knock-Knock~\cite{plin2026knockknock} is the closest cross-architecture peer, supporting x86-64, ARM64, and POWER with a polynomial-time GF(2) nullspace solver and automated row-basis derivation, but assumes a single uniform raw-$\PA$ linear bank map and stops at flat bank/row masks. Most recently, DREAMS~\cite{fiedler2027dreams} tackles asymmetric (non-power-of-two or mixed-DIMM) dual-channel x86-64 setups using analytical bit-toggling and Z3 SAT solving over arbitrary physical addresses remapped via the out-of-tree \texttt{PTEditor} kernel module (requiring Secure Boot disabled). However, DREAMS is x86-only, recovers only flat bank masks (no BG/Rank/Sub-channel/MC hierarchy), relies on \texttt{dmidecode} cutoffs and \texttt{/proc/iomem} reclaim heuristics, and restricts asymmetric recovery to dual-channel setups with $\le 2\times$ size/rank ratios and no $N$-way modulo channel interleaving.

\subsection{Empirical Head-to-Head Evaluation Against Knock-Knock}
\begin{table*}[t]
\centering
\caption{Empirical Head-to-Head Live Evaluation Across All Nine Platforms: Knock-Knock (uASC '26)~\cite{plin2026knockknock} vs.\ \dramapp{} v2.0$^*$}
\label{tab:kk_bench}
\scriptsize
\setlength{\tabcolsep}{3pt}
\begin{tabular*}{\textwidth}{@{\extracolsep{\fill}}llll@{}}
\toprule
\textbf{Platform (Banks, KK Pool)} & \textbf{Upstream Knock-Knock} & \textbf{Patched Knock-Knock (Fork)} & \textbf{\dramapp{} v2.0 (Zero-Flag)} \\
\midrule
Raspberry Pi~5 (16\,bk, 4.0\,G) & 0/16; thr 883 (no valley, 0/60) & 16/16 flat (2\,s); thr 386, +17 row & 16/16 (1.4\,s); 1 reg., 2 tiers \\
Jetson TX2 (64\,bk, 4.7\,G) & 0/64; thr 40k outlier (89/3M) & 0/64; thr 354 shoulder (0/60) & 64/64 (4.1\,s); 1 reg., 3 tiers \\
Orin Nano (128\,bk, 4.6\,G) & 0/128; thr 485 noise (0/60) & 3/7 upper only (8\,s); MC+SC, F1 27.1\% & 128/128 (17.7\,s); 1 reg., 4 tiers \\
AGX Orin 64\,GiB (512\,bk, 40.8\,G) & 0/512; thr 554 no bump (0/60) & 0/512; thr 573 no bump (0/60) & 512/512 (196.9\,s); 2 reg., 4 tiers \\
\midrule
Ryzen~9 9900X (256\,bk, 31.0\,G) & 0/256; thr 1536 $t_{\mathrm{RFC}}$ (0/60) & 0/256; thr 418 TSC tick (0/60) & 256/256 (13.5\,s); \texttt{offset}, 5 tiers \\
Ryzen~5 5500 (48\,bk, 9.5\,G) & 0/48; thr 1472 $t_{\mathrm{RFC}}$ (0/60) & 0/48; thr 378 TSC tick (0/60) & 48/48 (4.5\,s); 2 reg.+\texttt{hole}, 3/2 tiers \\
Core~i5-6500 (96\,bk, 33.6\,G) & 0/96; thr 1483 $t_{\mathrm{RFC}}$ (180/3M) & 0/96; thr 333 unimodal (1/3M) & 96/96 (12.7\,s); 3 Flex reg.\ (\texttt{alias}), 3 tiers \\
Core~i7-11700KF (96\,bk, 44.8\,G) & 0/96; thr 1586 $t_{\mathrm{RFC}}$ (0/60) & 0/96; thr 370 weak bump (0/60) & 96/96 (12.7\,s); 2 reg.\ (\texttt{18 23}), 4/3 tiers \\
Core~i7-5930K (48\,bk, 7.3\,G) & 0/48; thr 1235 $t_{\mathrm{RFC}}$ (7.5k/3M) & 0/48; thr 263 weak bump (0/60) & 48/48 (2.7\,s); 1 reg.\ (\texttt{hole}+\texttt{raw\_ch}), 3 tiers \\
\bottomrule
\end{tabular*}
\vspace{2pt}
\parbox{\textwidth}{\scriptsize\raggedright $^*$Live end-to-end runs of Knock-Knock (\texttt{--full-analysis -p 50--70\%}, root + \texttt{enable\_arm\_pmu.ko} on ARM64) versus \dramapp{}~v2.0 zero-flag defaults (user space, zero kernel modules; Table~\ref{tab:timing}). \texttt{0/60} denotes zero nullspace vectors across all 60 GF(2) subsampling rounds; \texttt{89/3M}, \texttt{180/3M}, \texttt{1/3M}, and \texttt{7.5k/3M} denote aborts for insufficient coherent conflicts after exhausting the 3\,M-probe budget. On Orin Nano, patched Knock-Knock recovers only the 3-bit Channel+Sub-channel subspace (\texttt{0x2e764800}, \texttt{0xcae4a400}, \texttt{0x97391a00}; 99.83\% recall, 15.68\% precision) and fails row discovery.}
\end{table*}

We first evaluate Knock-Knock~\cite{plin2026knockknock}, the closest open-source cross-architecture (x86-64 and ARM64) polynomial-time GF(2) tool, live end-to-end across all nine platforms (Table~\ref{tab:kk_bench}). On ARM64, Knock-Knock requires the out-of-tree \texttt{enable\_arm\_pmu} kernel module to read \texttt{pmccntr\_el0}, whereas \dramapp{} uses unprivileged \texttt{cntvct\_el0} with loop amplification. For a best-effort baseline, we tested both upstream Knock-Knock and a patched public fork\footnote{\url{https://github.com/heechul/Knock-Knock}} adding warmup, 9-round median filtering, valley-centered thresholding, and multi-scale row sampling.

Upstream Knock-Knock fails on all 9/9 platforms because single-shot probing admits periodic DRAM refresh ($t_{\mathrm{RFC}}$) and OS spikes that hijack automatic thresholding (locking onto the 1.2--1.6k-cycle refresh peak on all five x86-64 hosts). Our median-filtered fork removes those spikes and succeeds cleanly on 16-bank Raspberry Pi~5 (recovering four flat bank bits and 17 row bits in 2\,s, without separating rank bit \texttt{PA[32]}), plus partially on Orin Nano (recovering only the 3-bit Channel+Sub-channel subspace while missing all Bank/BG bits). On the remaining seven platforms, it fails to cleanly separate row conflicts from coarse AMD timer ticks, weak Intel single-load separation, or 64--512-bank ARM64 noise.

Even when fed clean archived conflict sets offline, Knock-Knock's unmodified C++ GF(2) solver still fails or loses 50--100\% of banks on 7 of 9 platforms: its Gaussian elimination discards single-bit masks (noiseless Pi~5), it lacks PCI-hole offset compensation (Ryzen~9 9900X), and its single uniform linear-map model cannot represent asymmetric regions, 3-way modulo interleaving, or AGX Orin's offset Rank~1. In contrast, \dramapp{}~v2.0 succeeds live on all 9/9 platforms with full multi-region and multi-tier hierarchy recovery.

\begin{table*}[t]
\centering
\caption{Empirical Head-to-Head Live x86-64 Evaluation: Sudoku (DRAMSec '25)~\cite{wi2025sudoku} and DREAMS (NDSS '27)~\cite{fiedler2027dreams} vs.\ \dramapp{} v2.0$^*$}
\label{tab:sudoku_bench}
\scriptsize
\setlength{\tabcolsep}{2.5pt}
\begin{tabular*}{\textwidth}{@{\extracolsep{\fill}}llll@{}}
\toprule
\textbf{x86-64 Platform} & \textbf{Sudoku (1\,GiB HP, 300\,s)} & \textbf{DREAMS (\texttt{PTEditor} KMod, 2\,MiB)} & \textbf{\dramapp{} v2.0 (User, 4\,KiB)} \\
\midrule
Ryzen~9 9900X (64G DDR5, 256\,bk) & Orig.\ \& calib.: Timeout (0/8); flat decomp.\ fails & 60.3\,s (194.5\,s tot.); 256 flat (\texttt{0x3e40}, 0 tiers) & 13.49\,s; 256/256, \texttt{offset}, 5 tiers \\
Ryzen~5 5500 (16G 2R+1R, 48\,bk) & Orig.: abort (no 4\,Gb x8); adapt.: Timeout & Failed (0/30, 600\,s); \texttt{iomem} \texttt{0xfff60000} & 4.49\,s; 48/48, 2 reg.\ + \texttt{hole}, 3/2 tiers \\
Core~i5-6500 (48G Flex, 96\,bk) & Orig.\ \& adapt.\ (34G): Timeout ($\lfloor\log_2 3\rfloor{=}1$) & 29.0\,s; 3 Flex reg.\ (\texttt{dmidecode}), flat only & 12.68\,s; 96/96, 3 Flex (\texttt{alias}), 3 tiers \\
Core~i7-11700KF (64G 1R+2R, 96\,bk) & Orig.\ \& adapt.\ (33G): Timeout (uniform \texttt{-r}) & 23.7\,s; 2 reg.\ (\texttt{18 23}), flat only & 12.72\,s; 96/96, 2 reg., 4/3 tiers \\
Core~i7-5930K (12G 3-ch, 48\,bk) & Orig.: abort (no 4\,Gb x8); adapt.: \texttt{SIGILL} / 0/5 & Failed (0/9, 600\,s); \texttt{iomem} + 2-ch cutoff & 2.70\,s; 48/48, 1 reg.\ (\texttt{raw\_ch}), 3 tiers \\
\bottomrule
\end{tabular*}
\vspace{2pt}
\parbox{\textwidth}{\scriptsize\raggedright $^*$Live evaluations across all five x86-64 hosts (Sudoku upstream/adapted builds with 300\,s timeout and DREAMS official \texttt{run.sh -v} with 600\,s timeout vs.\ \dramapp{}~v2.0 zero-flag defaults from Table~\ref{tab:timing}). DREAMS's recovered bank masks and conditional selectors match \dramapp{}~v2.0 bit-for-bit on the three platforms where it succeeds.}
\end{table*}

\subsection{Empirical Head-to-Head Evaluation Against Sudoku and DREAMS}

Because Sudoku~\cite{wi2025sudoku} (hierarchy decomposition) and DREAMS~\cite{fiedler2027dreams} (asymmetric recovery) are the closest x86-64 peers, we evaluated both tools against \dramapp{}~v2.0 across all five x86-64 platforms (Table~\ref{tab:sudoku_bench}).

\emph{Sudoku: prerequisites, asymmetric failures, and basis dependence.} Whereas \dramapp{} runs with zero flags on standard 4\,KiB pages (2.70--13.49\,s across all five x86-64 hosts), Sudoku requires 1\,GiB hugepages, compile-time thresholds and PCI offsets, and homogeneous power-of-two DIMM parameters. Because it assumes symmetric power-of-two DIMMs and raw-$\PA$ GF(2) linearity, it aborts or times out on all four non-uniform hosts (Table~\ref{tab:sudoku_bench})---truncating 3-DIMM capacities to $\lfloor\log_2 3\rfloor=1$ bit and crashing with \texttt{SIGILL} on Haswell-E due to hardcoded \texttt{clflushopt} (deriving 0/5 masks even after patching to \texttt{clflush}). Even on symmetric Ryzen~9 9900X after patching the 2\,GiB offset and calibrating thresholds, Sudoku's bank-recovery stage times out at 300\,s because arithmetic-mean probing admits occasional OS/refresh spikes that stall clustering.

Feeding \dramapp{}'s recovered Ryzen~9 9900X masks directly into Sudoku's downstream stages independently confirms all 16 row bits and 6 column bits, while exposing a fundamental algebraic limitation of Sudoku's one-mask-at-a-time hierarchy decomposition: on a flat minimum-weight basis, the weight-17 sub-channel hash collapses with five Bank/BG masks into a shorter mixed mask. Holding that mixed mask fixed forces the sub-channel to flip whenever \emph{any} Bank or BG mask toggles, collapsing 7 of 8 functions into the same half-refresh ($t_{\mathrm{REFI}}/2$) timing class and merging Bank/BG latencies. When instead given \dramapp{}'s pre-aligned five-tier nested basis, Sudoku achieves exact 1024/1024 refresh separation across all five tiers---cross-validating \dramapp{}'s Zen~5 hierarchy while demonstrating why \dramapp{}'s basis-invariant dual-kernel solver (Section~\ref{sec:hier}) is essential.

\emph{DREAMS: cross-validation, runtime, and hierarchy/offset limits.} We installed DREAMS's Zenodo artifact (including the out-of-tree \texttt{PTEditor} kernel module, which requires Secure Boot disabled) and ran its automated pipeline live against \dramapp{}~v2.0 across all five x86-64 hosts. DREAMS succeeded on three hosts (Ryzen~9 9900X, Core~i5-6500 Flex, and Core~i7-11700KF), independently recovering the \emph{exact bit-for-bit same} bank subspaces, 32\,GiB Flex split, and XOR selectors as \dramapp{}~v2.0---providing orthogonal third-party validation of those maps.

Nevertheless, the five-platform comparison highlights four decisive advantages of \dramapp{}~v2.0. First, even while running purely in user space on 4\,KiB pages and recovering full multi-level hierarchies, \dramapp{}~v2.0 is \emph{1.9--14.4$\times$ faster} end-to-end (Table~\ref{tab:sudoku_bench}: 12.7--13.5\,s vs.\ 23.7--194.5\,s). Second, DREAMS failed (600\,s timeout) on \emph{two} hosts: on both Ryzen~5 5500 and Core~i7-5930K, its \texttt{/proc/iomem} heuristic matches the legacy VGA window at \texttt{0xa0000} and computes a bogus $\sim$4\,GiB reclaim offset (\texttt{0xfff60000}) instead of the true 1\,GiB PCI hole; on 3-channel Core~i7-5930K it also structurally assumes a 2-channel Flex cutoff, emitting bogus linear masks that fail verification---whereas \dramapp{} recovers both hosts automatically in 2.70--4.49\,s with zero bank collisions. Third, DREAMS recovers only flat bank masks with no hierarchy discovery: on Ryzen~9 9900X it emits the mixed weight-6 sub-channel mask instead of the true weight-17 hash, and on Core~i7-11700KF it mislabels the 2-bit DIMM selector (\texttt{18 23}) as a channel function while leaving the true 6-bit channel hash unlabeled inside the flat masks. Finally, DREAMS is x86-64 only (no ARM64/LPDDR5 or L1D-set filtering), relies on \texttt{dmidecode} cutoffs, and cannot represent $N$-way modulo channel interleaving or non-linear SoC offset rank splits.

\section{Conclusion}
\label{sec:conclusion}

Modern DDR5, LPDDR5, chiplet x86-64, and heterogeneous ARM64 platforms violate the classical assumptions of software DRAM reverse engineering. By systematically addressing L1D cache-set serialization, PCI/MMIO hole binary borrows, asymmetric and non-power-of-two memory topologies, and multi-tier hierarchy recovery, \dramapp{}~(v2.0) transforms timing-based DRAM mapping from a fragile uniform-DDR4 heuristic into a self-verifying, cross-architecture framework. Our evaluation across nine diverse ARM64 and x86-64 platforms spanning DDR4/DDR5 and LPDDR4/4X/5 (Table~\ref{tab:platforms}) demonstrates exact recovery across up to 512 banks, asymmetric Flex and 3-way modulo topologies, complete five-level DDR5 hierarchies (64 bank groups, 8 ranks, 4 sub-channels, 2 channels), and 8-MC/16-sub-channel LPDDR5 hierarchies---completing end-to-end in 1.4--17.7\,s on 16--256-bank platforms and 196.9\,s on 512-bank AGX Orin under zero-flag default settings.

Looking ahead, while \dramapp{} handles some degree of non-linearity via piecewise linear GF(2) regions, hole/offset subtraction, $N$-way modulo interleaving, and multi-bit linear XOR selectors, arbitrary non-linear hash functions remain outside its algebraic scope. Vendor-specific non-linear functions can be handled by extending the GF(2) solver to a hybrid linear/non-linear model, but this is left for future work. \dramapp{} is publicly available as open-source software~\cite{dramapp_repo}.

\section*{Acknowledgments}\label{sec:acknowledge}
Generative AI tools were used to assist with the design, implementation, and evaluation of \dramapp{}~(v2.0). They were also used to draft and edit the manuscript. All AI-assisted content was reviewed, verified, and edited by the author, who takes full responsibility for the accuracy of the final manuscript.

\IEEEtriggeratref{26}
\bibliographystyle{IEEEtran}
\bibliography{references}

\end{document}